\documentclass[aps,prb,reprint,superscriptaddress,floatfix,nofootinbib,longbibliography]{revtex4-2}
\usepackage[utf8]{inputenc}
\usepackage[T1]{fontenc}
\usepackage{lmodern}
\usepackage{graphicx}
\usepackage{amsmath}
\usepackage{float}
\usepackage[colorlinks=true,linkcolor=blue,citecolor=blue,urlcolor=blue]{hyperref}
\usepackage{orcidlink}
\graphicspath{{./}}
\makeatletter
\AtBeginDocument{%
  \def\bibsection{\par\addvspace{1.5\baselineskip}\section*{References}}%
}
\let\MakeTextUppercase\@firstofone
\makeatother
\newcommand{\siteurl}{https://defectnet.defect-informatics.org/}
\newcommand{\repourl}{https://github.com/msehabibur/DefectNet}
\AtBeginDocument{\everymath{\rm}\everydisplay{\rm}}
\begin{document}

\title{A machine-learned potential for charged defects in chalcogenide semiconductors}

\author{Md Habibur Rahman\,\orcidlink{0000-0002-7705-984X}}
\email{imd.habiburrahman@gmail.com}
\affiliation{School of Materials Engineering, Purdue University, West Lafayette, Indiana 47907, USA}
\author{Yi Yang}
\affiliation{School of Materials Engineering, Purdue University, West Lafayette, Indiana 47907, USA}
\author{Brian DeCost\,\orcidlink{0000-0002-3459-5888}}
\affiliation{Materials Measurement Laboratory, National Institute of Standards and Technology, Gaithersburg, Maryland 20899, USA}
\author{Arun Mannodi-Kanakkithodi\,\orcidlink{0000-0003-0780-1583}}
\email{amannodi@purdue.edu}
\affiliation{School of Materials Engineering, Purdue University, West Lafayette, Indiana 47907, USA}

\begin{abstract}
Charged point defects control doping and carrier recombination in chalcogenide solar absorbers, but density functional theory (DFT) calculations of their many charge states and configurations are expensive. Here, we present \texttt{DefectNet}, a charge-aware machine-learned interatomic potential fine-tuned from the TECE foundation model on a DFT library of 7,184 bulk structures of II--VI, I--III--VI$_{2}$, and I$_{2}$--II--IV--VI$_{4}$ chalcogenide semiconductors, and a total of 15,853 defect charge states. One set of weights takes the total charge through a charge embedding and a charge-equilibration head, and the level of theory through six output heads. Starting from rattled structures, \texttt{DefectNet} relaxations reproduce the defect formation energies and charge transition levels of the PBEsol generalized gradient approximation (GGA) with root-mean-square errors of 0.34~eV and 0.22~eV and vacancy migration energy barriers with an error of 0.08~eV. The same model yields configuration-coordinate diagrams and charge-resolved phonons of a Bi defect complex in CdSe$_{0.06}$Te$_{0.94}$ and screens 76 defect types involving 101,580 relaxations across CdSe$_{x}$Te$_{1-x}$ and Cd$_{1-y}$Zn$_{y}$Te alloys. \texttt{DefectNet} could be used to reduce the number of DFT calculations by screening all candidate defects first, followed by targeted DFT and targeted experiments on the dopants, alloy compositions, and annealing conditions that it selects.
\end{abstract}

\maketitle

\section{Introduction}
Thin-film chalcogenides supply the second-largest share of photovoltaic modules after crystalline silicon. Alloying CdTe with Se and in situ group-V doping have raised the efficiency of CdSe$_{x}$Te$_{1-x}$ solar cells above 20~\%~\cite{munshi2018,mccandless2018,metzger2019}. Cu(In,Ga)(Se,S)$_{2}$ cells have reached 23.35~\%~\cite{nakamura2019}, whereas devices based on kesterite phase Cu$_{2}$ZnSn(S,Se)$_{4}$ have long stayed near 12.6~\%~\cite{wang2014czts}, a limitation which is often traced to their defects~\cite{siebentritt2013}. In these solar absorber materials, point defects can supply free carriers, compensate intentional doping, and act as recombination centers. For example, Kavanagh \textit{et al.} found that the Cd vacancy in CdTe has a negative-$U$ (0/$2-$) level 0.35~eV above the valence band maximum (VBM) and is a fast recombination center~\cite{kavanagh2021}. Predicting which defects form and where their levels lie therefore requires the formation energy of every relevant defect in every charge state as a function of the Fermi level and the growth conditions.

\begin{figure*}[!t]
\centering
\includegraphics[width=\textwidth]{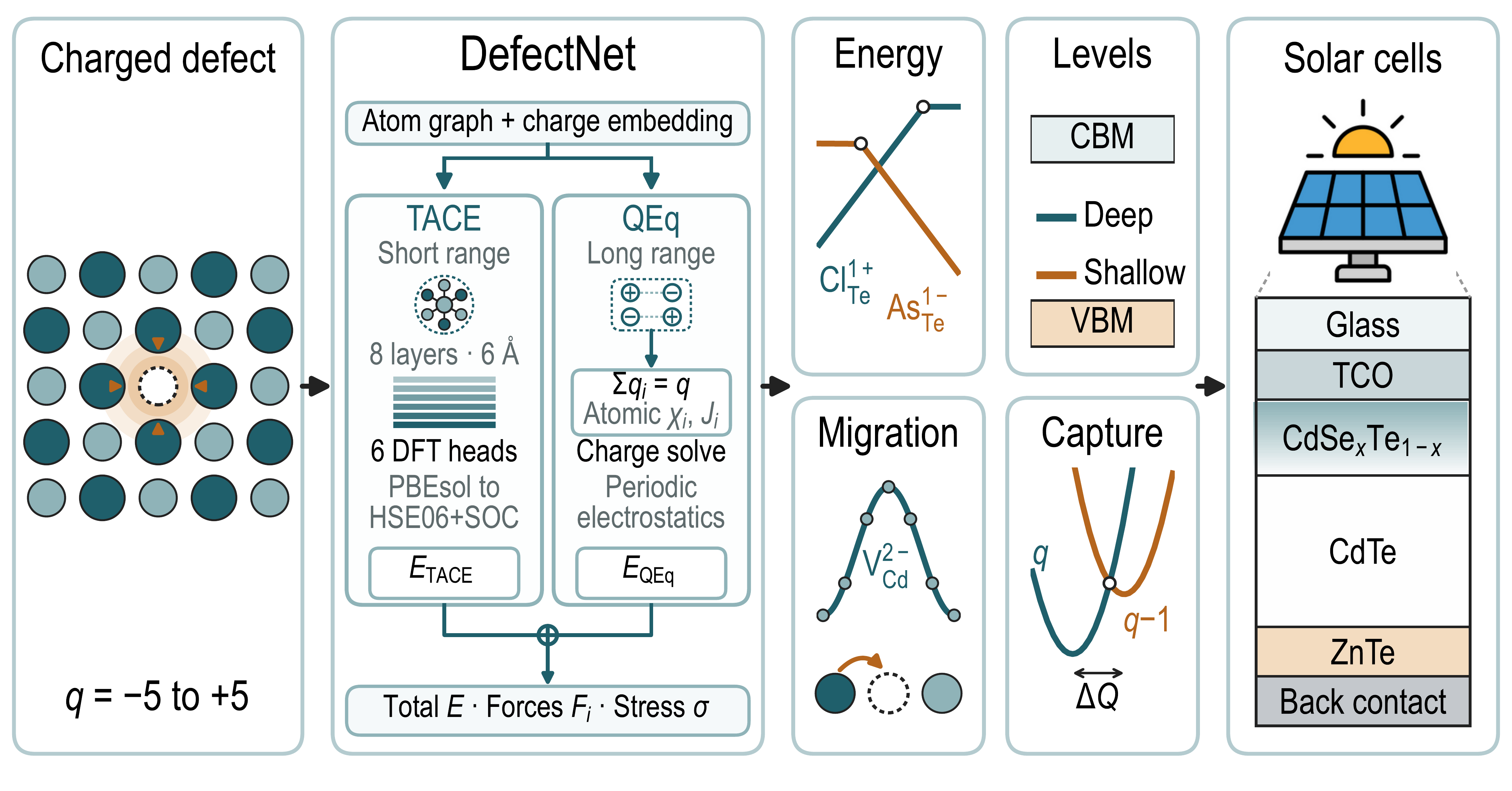}
\caption{Concept of \texttt{DefectNet}. A charged defect with total charge $q$ is passed to one potential. The atom graph and a charge embedding feed two branches: TACE gives the short-range energy $E_{TACE}$ through six DFT heads (PBEsol to HSE06+SOC), and the charge-equilibration (QEq) head solves for atomic charges $q_{i}$ that sum to $q$ and gives the long-range electrostatic energy $E_{QEq}$. Their sum gives the total energy, forces, and stress, from which the defect energies, transition levels, migration barriers, and capture curves are obtained for the layers of a CdSe$_{x}$Te$_{1-x}$/CdTe solar cell.}
\label{fig:concept}
\end{figure*}

Density functional theory (DFT) provides the relaxed structures and charge-state energies of point defects, but the calculations are expensive~\cite{freysoldt2014}. For each defect, a supercell of a few hundred atoms must be relaxed separately in every charge state, and each charged cell needs a finite-size image correction~\cite{fnv2009,kumagai2014}. Workflows now automate these calculations~\cite{doped2024,pmgdefects2024}, and high-throughput studies cover hundreds of defects and compounds~\cite{broberg2023,kumagai2021ov}. However, multinary chalcogenide compounds in different chemical spaces encompass many compositions and cation orderings. Therefore, this cost still limits most studies to a few compounds and a few defects.

Molecular dynamics with interatomic potentials has long been used to study semiconductors with vacancy defects, such as zinc-blende CdSe nanowires~\cite{chowdhury2021cdse} and silicene~\cite{rahman2021silicene}. Machine learning interatomic potentials (MLIPs) provide the energies and forces used during structure relaxation at a fraction of the cost of full DFT. Universal MLIPs, including M3GNet~\cite{m3gnet}, CHGNet~\cite{chgnet}, MACE-MP-0~\cite{macemp2023}, MatterSim~\cite{mattersim2024}, ORB~\cite{orb2024}, and UMA~\cite{uma2025}, are trained on large bulk datasets~\cite{jain2013,omat24} and now rank compounds by stability with good reliability~\cite{matbench}. However, most of these models are trained on near-equilibrium neutral bulk structures~\cite{deng2025soft}; on defect supercells of CdTe-based compounds, they show errors of (60 to 100)~meV/atom~\cite{rahman2026pccp}. Moreover, most of the current MLIP models trained for solids take only the elements and atomic positions as inputs. Therefore, they assign the same energy and forces to neutral and charged cells at a fixed geometry.

To address this limitation, charge-equilibration and long-range electrostatic schemes~\cite{ghasemi2015,ko2021,shaidu2024,gao2022,baldwin2026,batatia2026polar,physnet2019} and networks that take the total charge as an input~\cite{xie2020,spookynet2021} have been developed, and they allow charged and neutral systems to have different energies. For charged defects in semiconductors, we previously trained individual ML potential models for different charge states, within a framework called ``DeFecT-FF''~\cite{rahman2026pccp}. More recently, Wang, Mosquera-Lois, and Walsh added a global charge embedding to an ML potential for defects in one semiconductor, Sb$_{2}$Se$_{3}$~\cite{wang2026prxe}. A single potential for neutral and charged defects across several semiconductor families and levels of theory is thus still missing. Fine-tuning a foundation model is a practical route to developing a defect ML potential by using relatively modest quantities of new data~\cite{radova2025}.

In this work, we bring together our previously published bulk and defect calculations~\cite{rahman2026ees,rahman2026pccp} into a common library and use the data to fine-tune a model called \texttt{DefectNet} from TECE, a foundation model of Xu, Xie, and Hu~\cite{tece2026} that is implemented in their Tensor Atomic Cluster Expansion (TACE) code~\cite{tace2025}. \texttt{DefectNet} takes the total charge through a charge embedding and a charge-equilibration head, and the level of theory (or DFT functional) through a separate output head. As a result, one set of backbone weights describes neutral and charged defects across three different chalcogenide compound families and for total charges from $-5$ to $+5$. We evaluated \texttt{DefectNet} using full relaxations from rattled defect geometries, charged-vacancy nudged elastic band (NEB) paths and barriers, configuration-coordinate diagrams, and phonon modes, and eventually applied it to study charged defects across the entire series of CdSe$_{x}$Te$_{1-x}$ and Cd$_{1-y}$Zn$_{y}$Te alloys. \textbf{Figure~\ref{fig:concept}} outlines the approach used in this work.

\begin{table}[!t]
\centering
\caption{Our earlier studies which serve as sources of the DFT data that constitute the defect library in this work. The data of each study are openly available with the original publication.}
\label{tab:prior}
\begin{ruledtabular}
\scriptsize\renewcommand{\arraystretch}{1.0}
\begin{tabular}{@{}p{2.45cm}p{2.6cm}p{3.1cm}@{}}
\raggedright Study & \raggedright Materials & \raggedright Data in the library \tabularnewline
\hline
\raggedright APL Mach. Learn. (2024)~\cite{rahman2024aplml} & \raggedright Group IV, III--V, and II--VI zinc-blende semiconductors & \raggedright Native defects and impurities \tabularnewline
\raggedright Surf. Interfaces (2023)~\cite{rahman2023surfin} & \raggedright ZnIn$_{2}$X$_{4}$ (X = S, Se, Te) & \raggedright Native defects and dopants \tabularnewline
\raggedright Mater. Adv. (2024)~\cite{rahman2024matadv} & \raggedright ZnIn$_{2}$S$_{4}$ & \raggedright 172 single-atom co-catalysts (Co$_{In}$, Ni$_{Zn}$, Au$_{S}$) \tabularnewline
\raggedright Comput. Mater. Sci. (2025)~\cite{rahman2025cms} & \raggedright Non-mixed ternary and quaternary chalcogenides & \raggedright Bulk properties \tabularnewline
\raggedright Sol. Energy Mater. Sol. Cells (2025)~\cite{rahman2025solmat} & \raggedright CdSe$_{x}$Te$_{1-x}$ & \raggedright Dopants and defect complexes \tabularnewline
\raggedright IEEE PVSC (2025)~\cite{rahman2025pvsc} & \raggedright Cd/Zn--Se/Te compounds & \raggedright Defect configurations \tabularnewline
\raggedright Phys. Chem. Chem. Phys. (2026)~\cite{rahman2026pccp} & \raggedright Cd/Zn--Te/Se/S compounds & \raggedright Native defects, dopants, and complexes \tabularnewline
\raggedright EES Sol. (2026)~\cite{rahman2026ees} & \raggedright Mixed and non-mixed I--III--VI$_{2}$ and I$_{2}$--II--IV--VI$_{4}$ chalcogenides & \raggedright HSE06+SOC bulk properties of 6,763 orderings and native defects \tabularnewline
\end{tabular}
\end{ruledtabular}
\end{table}

\section{Results}

\subsection{A unified bulk and defect library}\label{sec:library}
\begin{figure*}[!t]
\centering
\includegraphics[width=\textwidth]{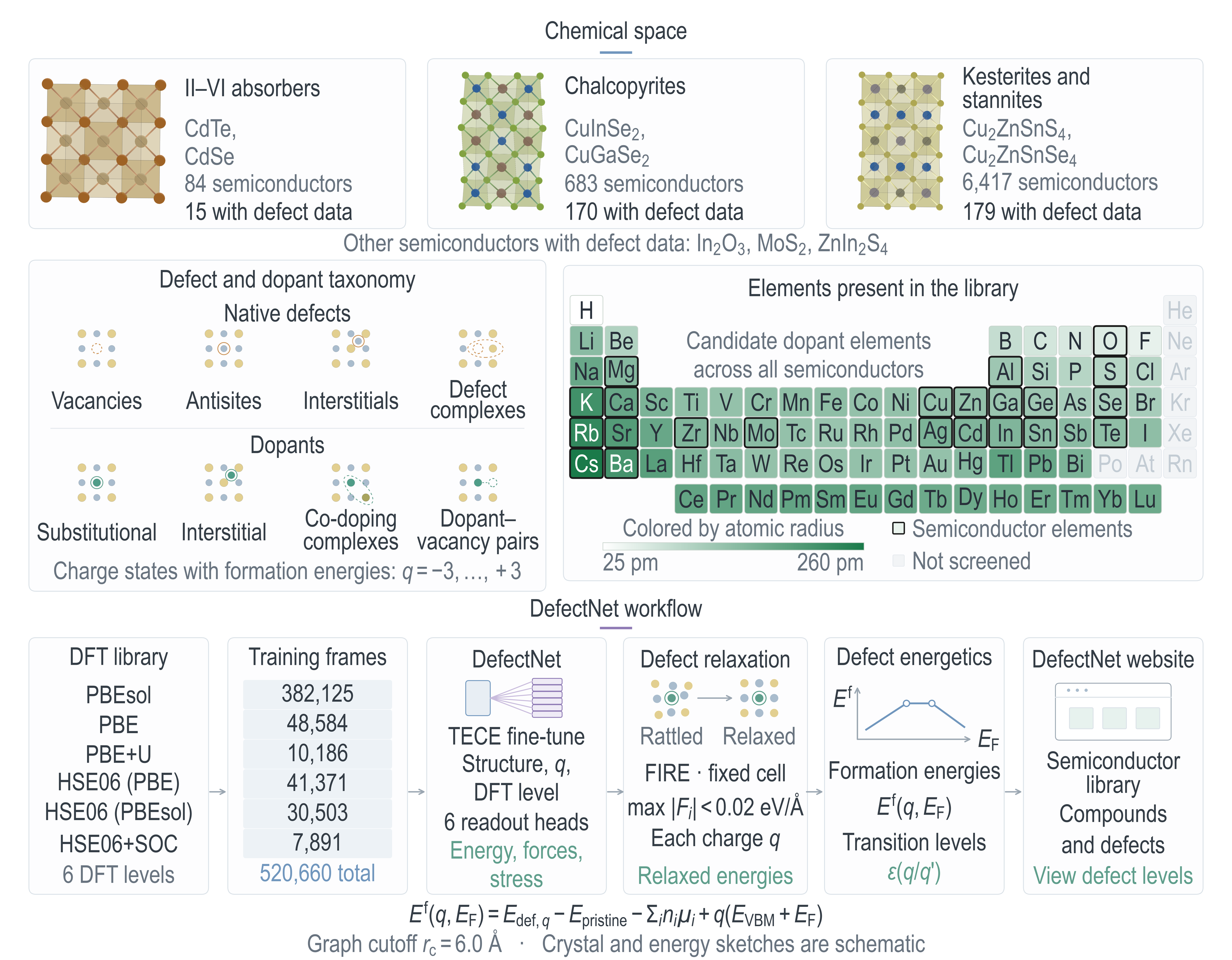}
\caption{Overview of the defect library and the \texttt{DefectNet} workflow. Top: the three semiconductor families, with the number of compounds (each composition and cation ordering counted once) and the number with defect data available. Middle: the defect and dopant types and the 78 elements of the library, colored by atomic radius. Bottom: from the six DFT levels of theory to the fine-tuned model, defect relaxation, defect energetics, and the \texttt{DefectNet} website.}
\label{fig:overview}
\end{figure*}

\begin{figure*}[!t]
\centering
\includegraphics[width=\textwidth]{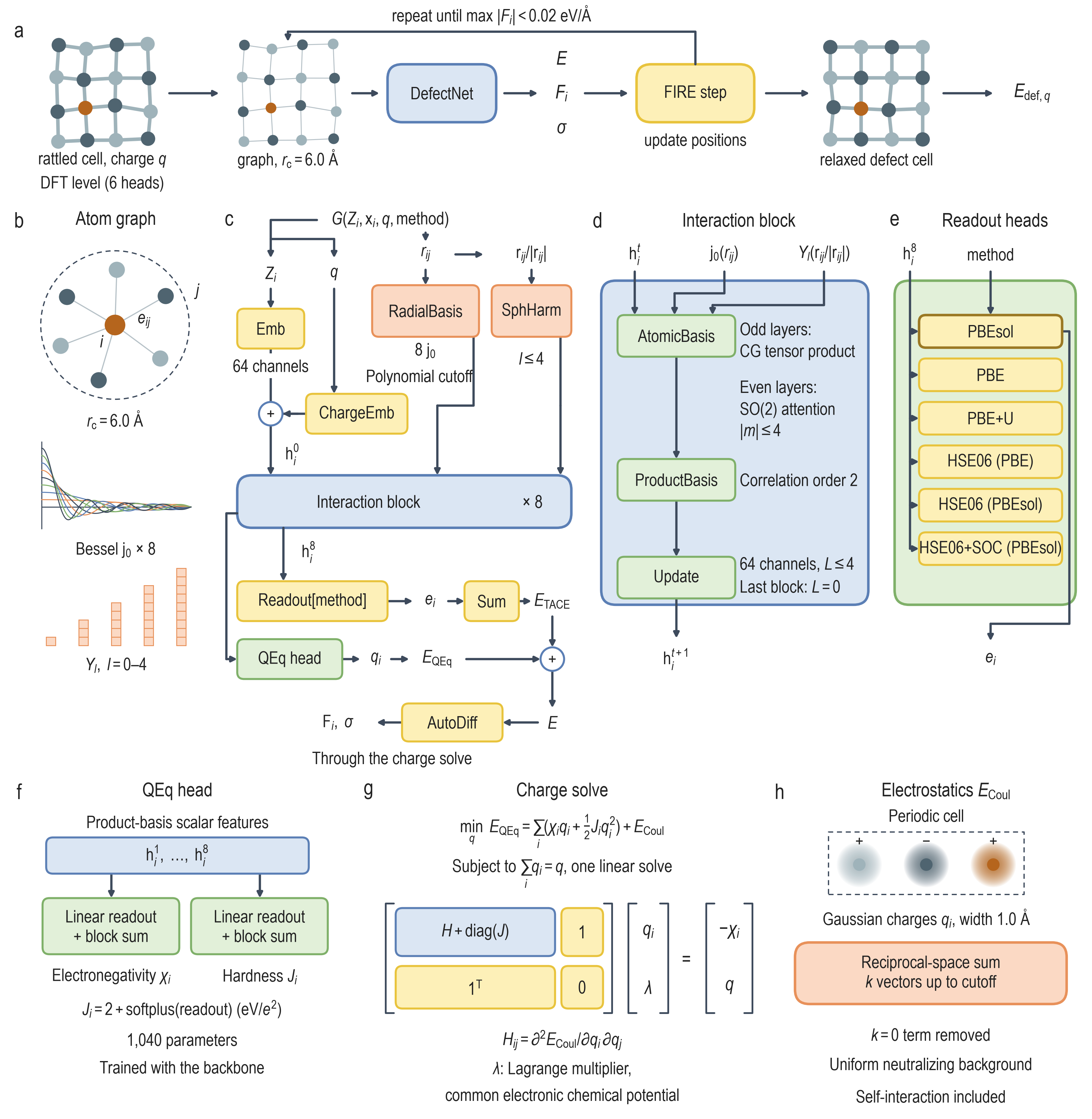}
\caption{\texttt{DefectNet} architecture, following the TECE design of Ref.~\citenum{tece2026}. (a) A rattled supercell with charge $q$ and a chosen level of theory is converted to a graph; \texttt{DefectNet} predicts $E$, $F_{i}$, and $\sigma$, and the fast inertial relaxation engine (FIRE)~\cite{bitzek2006} relaxes the atomic positions to 0.02~eV/\AA. (b) Atom graph within cutoff $r_{c} = 6.0$~\AA, with eight Bessel radial functions and spherical harmonics up to $l = 4$. (c) The element and charge embeddings give $h_{i}^{0}$, eight interaction blocks update it, the head of the chosen level of theory gives $E_{TACE}$, and the QEq head gives atomic charges $q_{i}$ and $E_{QEq}$; forces and stresses follow from $E = E_{TACE} + E_{QEq}$ through the charge solve. (d) Interaction block. (e) Six readout heads. (f) QEq head. (g) Charge solve at the total charge $q$ of the cell. (h) Electrostatics of Gaussian charges in the periodic cell.}
\label{fig:arch}
\end{figure*}

\begin{figure*}[!t]
\centering
\includegraphics[width=\textwidth]{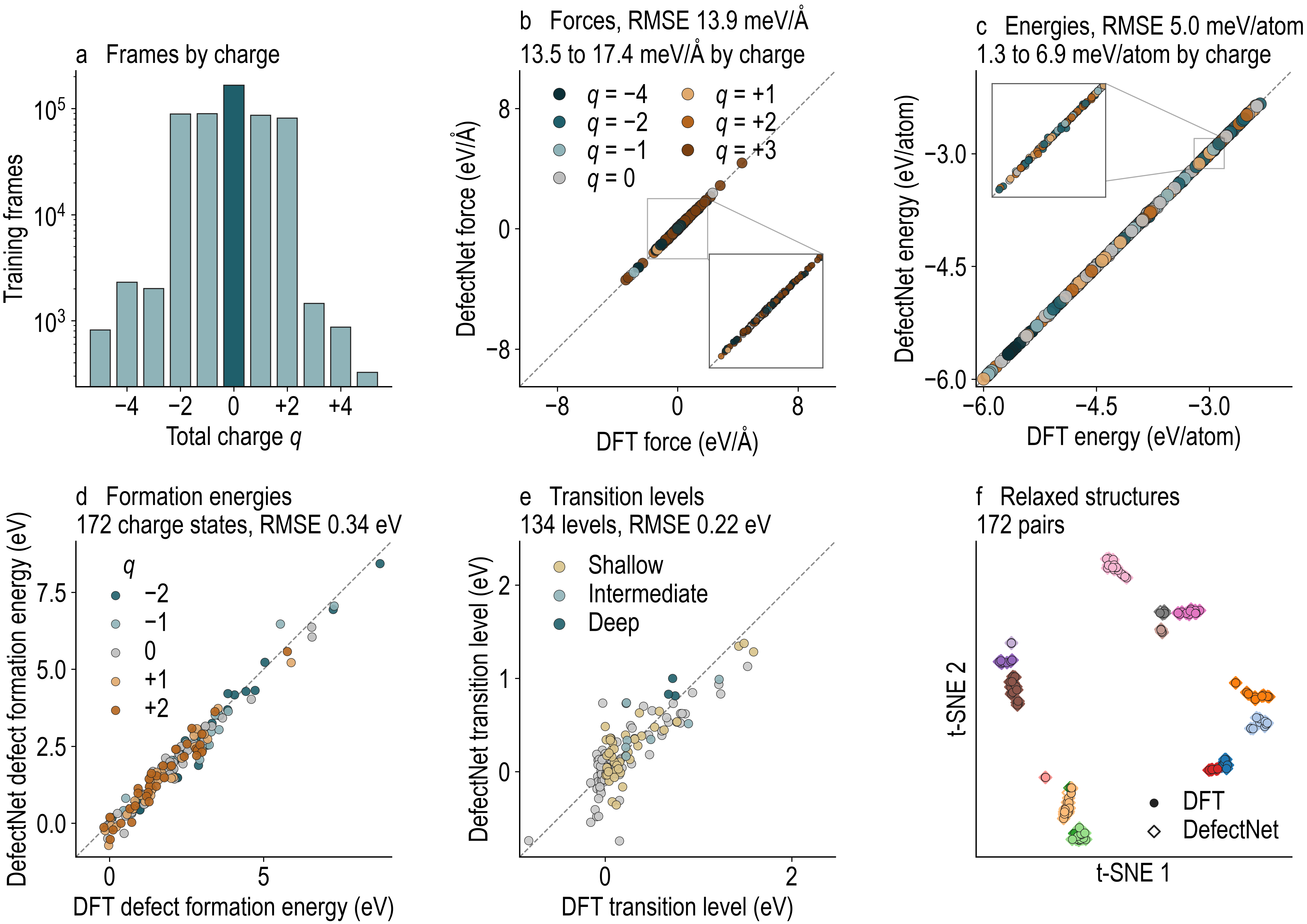}
\caption{Training data and accuracy of \texttt{DefectNet}. (a) Total number of training frames by total charge $q$. \texttt{DefectNet} vs DFT parity plots for (b) atomic forces, and (c) energy per atom on the held-out validation frames, each with its own head and charge, colored by $q$; each panel shows a random sample of the same size for every charge state (1,000 force components and 150 frames), whereas the root-mean-square errors (RMSEs) use all frames of \textbf{Table~\ref{tab:val}}, and the insets magnify the densest regions. (d) Defect formation energy at Fermi level $E_{F} = 0$, colored by charge state, and (e) defect charge transition levels after relaxation from rattled starts, against PBEsol DFT; gray in (e) marks levels outside the DFT gap. (f) t-distributed stochastic neighbor embedding (t-SNE) map of the DFT- and \texttt{DefectNet}-relaxed structures, colored by semiconductor and joined in pairs.}
\label{fig:acc}
\end{figure*}

\textbf{Figure~\ref{fig:overview}} summarizes the chemical space, defect types, and model workflow considered in this work. We focus on three families of tetrahedrally bonded semiconductors that share the zinc-blende parent lattice. In the two multinary families, most compositions are computed in two cation orderings, as in Ref.~\citenum{rahman2026ees}: ordering I is the chalcopyrite type for I--III--VI$_{2}$ and the kesterite type for I$_{2}$--II--IV--VI$_{4}$, and ordering II is the CuAu type and the stannite type, respectively. We count each computed ordering as one bulk structure. Of the 7,184 bulk structures, most belong to the I$_{2}$--II--IV--VI$_{4}$ family, and the library also includes defect calculations for materials such as In$_{2}$O$_{3}$, MoS$_{2}$, and ZnIn$_{2}$S$_{4}$. Many of these data come from our earlier studies (\textbf{Table~\ref{tab:prior}}), for which the associated DFT datasets are already openly available. The library combines them with any new calculations to create one searchable set on the \texttt{DefectNet} website (\url{\siteurl}; \textbf{Figure~\ref{fig:website}} and Supplementary Note~1). The complete defect dataset contains 15,853 defect charge states in 367 semiconductors, with 78 elements present as constituents or dopants.

For each computed ordering in multinary chalcogenide compounds, the library contains the formation energy, the decomposition energy with respect to the competing phases, the band gap from the Perdew--Burke--Ernzerhof (PBE) functional revised for solids (PBEsol) and from the Heyd--Scuseria--Ernzerhof hybrid functional with spin--orbit coupling (HSE06+SOC), the dielectric constant, and the spectroscopic limited maximum efficiency (SLME)~\cite{yu2012}. Each property is available for 96 to 99~\% of the 6,794 HSE06+SOC orderings (\textbf{Figure~\ref{fig:library}}). More than 40~\% of the stable orderings have HSE06+SOC band gaps between 1.0 and 2.0~eV, and the selected multinary candidates reach SLME values of about 30~\% (\textbf{Table~\ref{tab:promising}}). The PBEsol lattice constants lie within 1.5~\% of the measured values, and the shallow acceptor levels within about 0.1~eV (\textbf{Table~\ref{tab:bench}}).

The defect formation energies also differ between the binary and multinary compounds (\textbf{Figure~\ref{fig:library}(f)}). The lowest defect formation energies are typically lower in the I--III--VI$_{2}$ and I$_{2}$--II--IV--VI$_{4}$ families than in the II--VI family, by about 0.7~eV at the VBM and 1.4~eV at the conduction band minimum (CBM). In particular, cation vacancies and anti-site substitutions cost less energy in the multinary lattices, as found earlier for CuInSe$_{2}$ and Cu$_{2}$ZnSnS$_{4}$~\cite{zhang1998,chen2013}.

\subsection{\texttt{DefectNet} architecture and training}\label{sec:model}
\texttt{DefectNet} uses the TECE architecture developed by Xu, Xie, and Hu~\cite{tece2026}, as implemented in their TACE code~\cite{tace2025}, and starts from their TECE foundation model~\cite{tece2026,tacehf}, which was trained on the OMat24, sAlex, and MPTrj datasets~\cite{omat24,chgnet}. All architectural components are available in the TACE code. Our contribution is the defect data, the choice of output heads, the training of the charge embedding and the charge-equilibration head, and the fine-tuning strategy (\textbf{Figure~\ref{fig:arch}} and Supplementary Note~2). The model connects atoms within 6.0~\AA\ and builds equivariant many-body features, as in the atomic cluster expansion~\cite{drautz2019}. Each of its eight interaction blocks passes information one cutoff further. Therefore, the energy of an atom can depend on every atom of the supercell.

\begin{table*}[!t]
\caption{Energy and force RMSEs for three different ways of including the total charge, for the 10,573 validation frames sampled in \textbf{Figure~\ref{fig:acc}(b,c)}. Embedding: the third-stage weights, with the charge embedding only. QEq: the QEq head without the charge embedding. Both: the charge embedding and the QEq head, which is the final \texttt{DefectNet} model used throughout this work.}
\label{tab:val}
\begin{ruledtabular}
\begin{tabular}{lrcccccc}
 & & \multicolumn{3}{c}{Energy RMSE (meV/atom)} & \multicolumn{3}{c}{Force RMSE (meV/\AA)} \\
Level of theory & Frames & Embedding & QEq & Both & Embedding & QEq & Both \\
\hline
PBEsol & 7,761 & 2.5 & 10.2 & 2.3 & 12.7 & 28.1 & 12.7 \\
PBE & 980 & 8.8 & 16.8 & 6.4 & 19.0 & 53.7 & 18.1 \\
HSE06 (PBE geometries) & 870 & 6.9 & 18.3 & 5.7 & 23.2 & 92.3 & 22.2 \\
HSE06 (PBEsol geometries) & 583 & 11.1 & 11.6 & 10.9 & 20.1 & 21.3 & 20.5 \\
HSE06+SOC (PBEsol geometries) & 148 & 11.4 & 11.4 & 10.8 & 21.9 & 24.9 & 22.0 \\
PBE+U & 231 & 18.3 & 28.6 & 16.4 & 20.9 & 55.1 & 22.0 \\
\hline
Neutral & 2,927 & 7.2 & 8.3 & 6.9 & 13.6 & 20.2 & 13.6 \\
Charged & 7,646 & 4.9 & 13.8 & 4.0 & 14.0 & 37.2 & 13.9 \\
All & 10,573 & 5.6 & 12.5 & 5.0 & 13.9 & 34.4 & 13.9 \\
\end{tabular}
\end{ruledtabular}
\end{table*}

\begin{figure*}[!t]
\centering
\includegraphics[width=\textwidth]{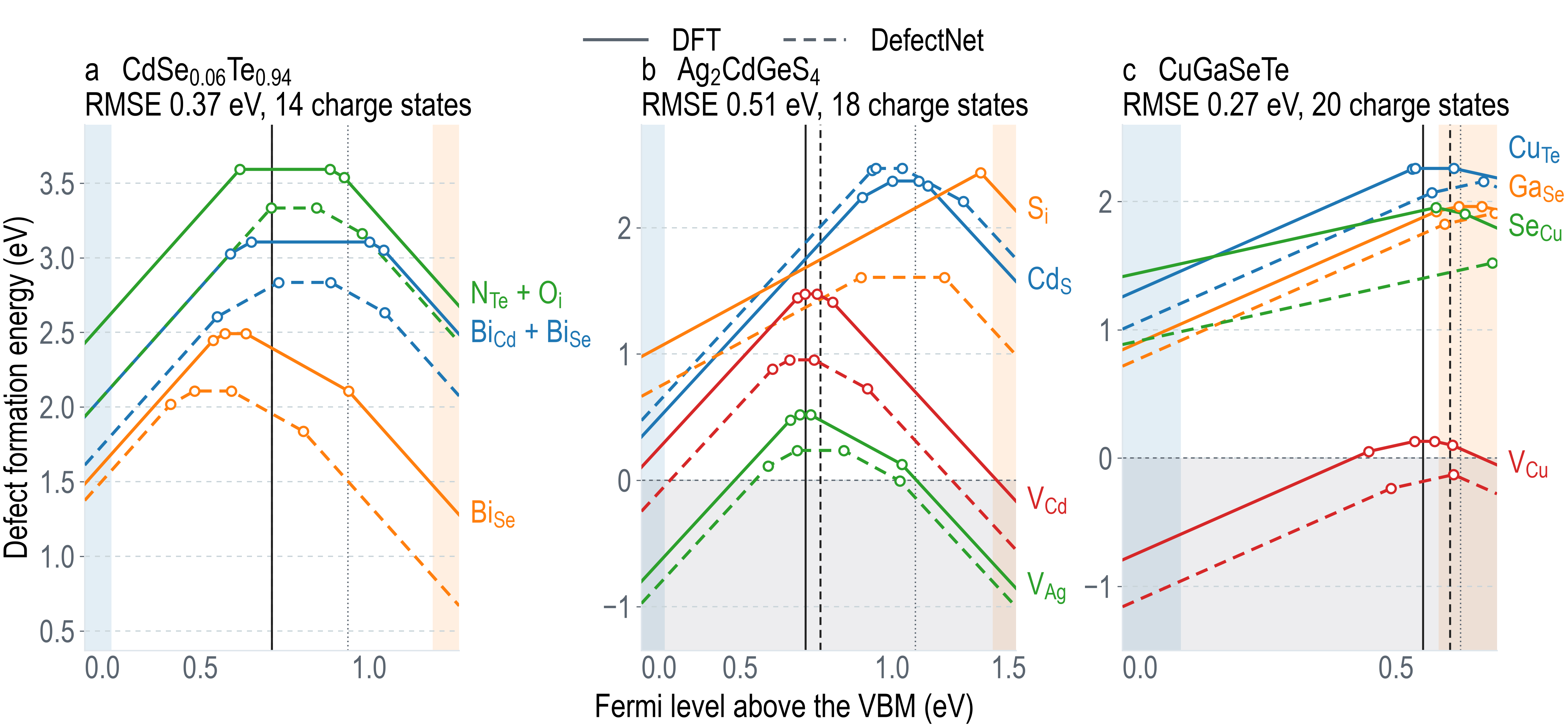}
\caption{Defect formation energy plotted against the Fermi level from DFT (solid) and \texttt{DefectNet} (dashed) relaxations for (a) CdSe$_{0.06}$Te$_{0.94}$ in the Te-rich/Cd-poor chemical potential limit, (b) Ag$_{2}$CdGeS$_{4}$ in ordering II in the Ag-rich/Cd-poor limit with CdS and GeS$_{2}$, and (c) CuGaSeTe in ordering II in the Cu-rich/Ga-poor limit. The PBEsol energies are shifted to the HSE06 VBM and the Fermi level spans the HSE06 gap; the dotted line marks the PBEsol CBM, open circles the transition levels, and black vertical lines indicate the self-consistent equilibrium Fermi level at 300~K (solid DFT, dashed \texttt{DefectNet}). The HSE06 band gap (without SOC) is 1.40~eV for CdSe$_{0.06}$Te$_{0.94}$, and no finite-size correction is applied.}
\label{fig:ef}
\end{figure*}

In \texttt{DefectNet}, each element is first embedded into a set of feature channels. A small multilayer perceptron then maps the total charge $q$ of the cell to rotation-invariant ($l = 0$) channels, and this charge embedding is added to the element embedding. As a result, the same atoms in a neutral and in a charged cell start from different features. In addition, a charge-equilibration (QEq) head~\cite{ghasemi2015,ko2021} adds the long-range electrostatic energy of atomic charges over the whole periodic cell. For this purpose, it predicts an electronegativity $\chi_{i}$ and a hardness $J_{i}$ for each atom, and the atomic charges $q_{i}$ minimize the QEq energy under the constraint $\sum_{i} q_{i} = q$. The forces and the stress are then derivatives of the total energy $E = E_{TACE} + E_{QEq}$, taken through this charge solve. Finally, the level of theory selects one of six readout heads (PBEsol, PBE, PBE+U, HSE06 on PBE, HSE06 on PBEsol, and HSE06+SOC on PBEsol). All interaction blocks are shared. Therefore, the smaller hybrid-functional datasets use the same structural representation as the large PBEsol set.

With this architecture, we trained the model on 520,660 frames from the bulk and defect calculations in the library (\textbf{Figure~\ref{fig:acc}(a)} and \textbf{Figure~\ref{fig:training}}). About three quarters of them are PBEsol frames, and the total charges run from $-5$ to $+5$. Fine-tuning proceeded in four stages (Methods). The first two stages adapted the foundation model to the library. The third stage added a loss term for the total cell energy, which ties the energies of the large supercells more closely to DFT. Finally, the fourth stage added the QEq head, with both of its readouts starting at zero, and repeated the third stage with all weights trained.

\subsection{Accuracy on held-out DFT frames}\label{sec:accuracy}
We first evaluated the energies and forces predicted for held-out DFT frames (\textbf{Figure~\ref{fig:acc}(b,c)}). The energies give a root-mean-square error (RMSE) of 5.0~meV/atom, and the forces give an RMSE of 13.9~meV/\AA. When all 11,025 validation frames are included, these errors rise to 8.2~meV/atom and 18.6~meV/\AA\ (\textbf{Table~\ref{tab:valall}}). The charged cells have smaller energy errors than the neutral cells. By level of theory (\textbf{Table~\ref{tab:val}}), PBEsol has the most training data and the smallest RMSE, whereas the HSE06, HSE06+SOC, and PBE+U heads, which are trained on far fewer frames, give energy errors two to seven times larger. These validation frames were held out one by one and mostly come from semiconductors that are also in the training set. Therefore, these errors describe performance within the chemical space of the defect library.

\begin{figure*}[!p]
\centering
\includegraphics[width=\textwidth]{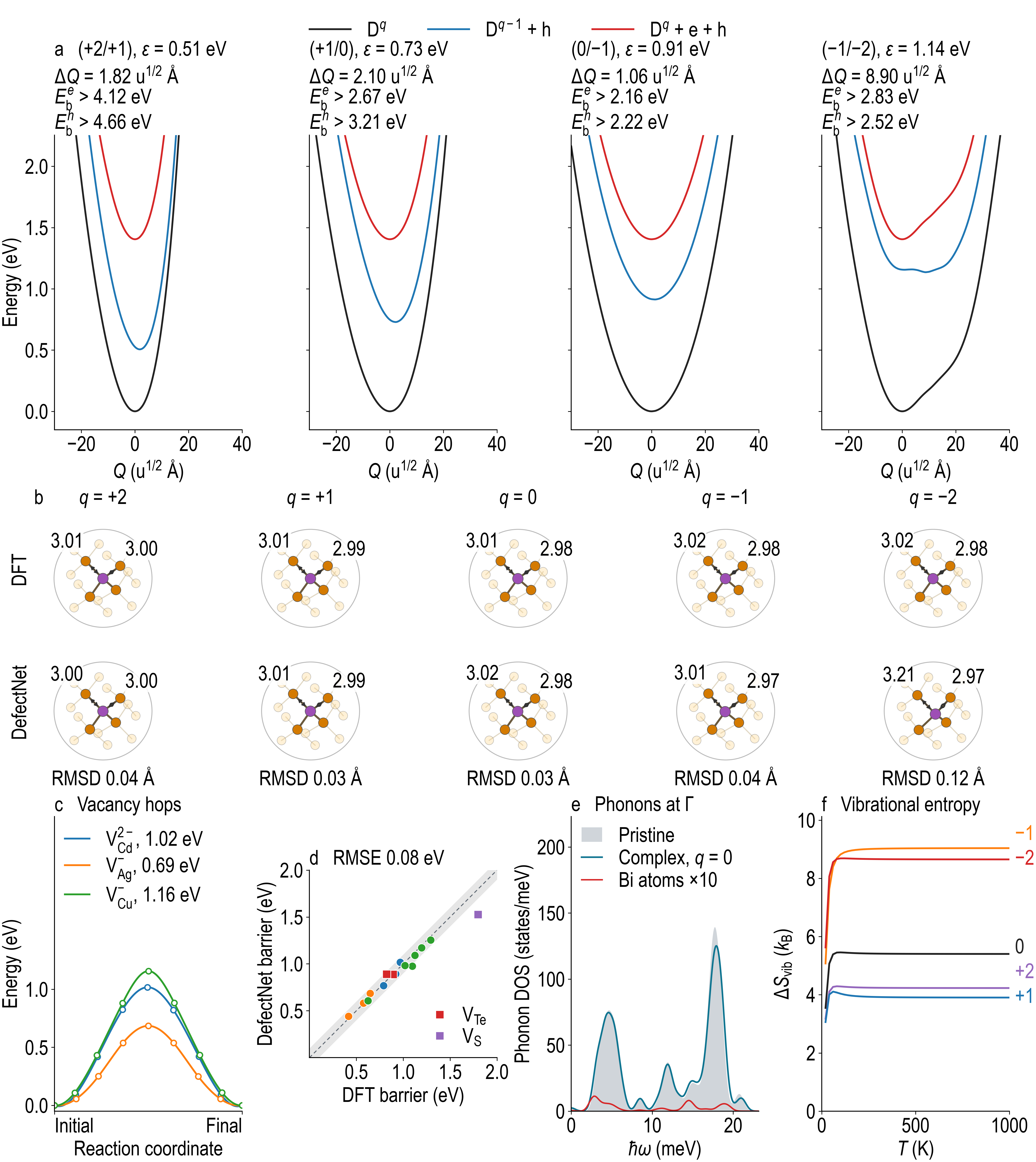}
\caption{Defect properties beyond formation energies from \texttt{DefectNet} (PBEsol head). (a) Configuration-coordinate diagrams for the Bi$_{Cd}$ + Bi$_{Se}$ defect complex in CdSe$_{0.06}$Te$_{0.94}$ for its four transition levels in the HSE06 gap; D$^{q}$ + e + h is D$^{q}$ raised by the 1.40~eV HSE06 gap (without SOC) of Figure~\ref{fig:ef}(a), and the capture barriers are lower bounds. (b) The Bi$_{Cd}$ site of the complex in its five charge states from PBEsol DFT and from \texttt{DefectNet} (Cd yellow, Te orange, Bi purple), with two Bi--Te distances (\AA) and the root-mean-square deviation (RMSD) over the 32 atoms within 5~\AA\ of either Bi atom. (c) NEB pathways of three cation-vacancy hops computed using \texttt{DefectNet}. (d) Comparison of NEB energy barriers for 17 hops from \texttt{DefectNet} and DFT; cation vacancies use the same colors as (c); the gray band marks 0.1~eV spread. (e) $\Gamma$-point phonon density of states of the pristine and neutral-complex cells. (f) Vibrational entropy of the defect complex for each charge state.}
\label{fig:beyond}
\end{figure*}

\textbf{Table~\ref{tab:val}} also compares three ways of including the total charge, scored on the same frames. The QEq head alone gives energy and force errors more than twice those of the other two models. Moreover, it is less accurate for the charged frames than for the neutral ones, which shows that the charge solve alone does not separate the charge states. In contrast, adding the QEq head to the charge embedding lowers the energy RMSE further, mainly for the charged frames, while the force RMSE stays the same. Part of this gain, however, may come from the additional training steps of the final model.

\subsection{Defect formation energies and transition levels from \texttt{DefectNet} relaxations}\label{sec:bench}
A small error on stored DFT frames does not guarantee that the model will recover the relaxed defect structure~\cite{fu2022forces}. We therefore relaxed 172 PBEsol defect charge states in 15 semiconductors with \texttt{DefectNet}, starting from perturbed structures. Each supercell was rattled and then relaxed at fixed cell with \texttt{DefectNet} and the fast inertial relaxation engine (FIRE)~\cite{bitzek2006} (Methods). Each method took its chemical potentials from its own energies of the same competing phases, as a calculation with \texttt{DefectNet} alone would, and neither method includes a finite-size correction. For all but two of these charge states, the DFT relaxation frames are in the training set. Therefore, these relaxations test how well the model recovers known minima from perturbed starts.

Across these relaxations, the formation energies span about 10~eV and show an RMSE of 0.34~eV (\textbf{Figure~\ref{fig:acc}(d)}). The transition levels show an RMSE of 0.22~eV, with a similar error for the levels inside the DFT band gap (\textbf{Figure~\ref{fig:acc}(e)}); this accuracy is comparable to that of the CdTe-specific DeFecT-FF models~\cite{rahman2026pccp}. We also compared the relaxed structures in a t-distributed stochastic neighbor embedding (t-SNE) map~\cite{vandermaaten2008tsne} of the smooth overlap of atomic positions (SOAP) vectors~\cite{bartok2013soap} of the atoms that displace the most. The map separates the cells by semiconductor, and for each semiconductor every DFT structure lies close to the corresponding \texttt{DefectNet} structure (\textbf{Figure~\ref{fig:acc}(f)}).

For screening, the key question is whether these errors change the most stable charge state of each defect and, in turn, the Fermi level (\textbf{Figure~\ref{fig:ef}}). For CdSe$_{0.06}$Te$_{0.94}$, and Ag$_{2}$CdGeS$_{4}$ and CuGaSeTe in ordering II, the \texttt{DefectNet} curves follow the DFT curves closely and largely maintain the energy order of the defects (e.g., V$_{Cu}$ below Ga$_{Se}$, Se$_{Cu}$, and Cu$_{Te}$ in CuGaSeTe). Consequently, the self-consistent Fermi level at 300~K moves by at most 0.07~eV.

\subsection{Carrier capture, migration, and vibrational entropy from \texttt{DefectNet}}\label{sec:beyond}
To test carrier capture, migration, and vibrations (\textbf{Figure~\ref{fig:beyond}}), we first considered Bi$_{Cd}$ + Bi$_{Se}$ in CdSe$_{0.06}$Te$_{0.94}$, a defect complex with four transition levels in the HSE06 gap. For each level, we computed the energies of both charge states along the configuration coordinate $Q$~\cite{alkauskas2014}. The (+2/+1), (+1/0), and (0/$-1$) levels have small shifts between the minima and relaxation energies below 0.02~eV. In contrast, for the ($-1$/$-2$) transition, \texttt{DefectNet} finds a much larger distortion, with a $\Delta Q$ at least four times larger, and the $-2$ curve is clearly anharmonic (\textbf{Figure~\ref{fig:beyond}(a)}). For none of the four levels do the two curves cross within the sampled range, and thus every classical capture barrier exceeds 2.1~eV. Therefore, in this one-dimensional classical picture, the complex is not an efficient nonradiative center, in contrast with V$_{Cd}$ in CdTe~\cite{kavanagh2021,kavanagh2022fd}. The \texttt{DefectNet} minima of the $+2$ to $-1$ states match DFT closely (\textbf{Figure~\ref{fig:beyond}(b)}). In the $-2$ state, however, \texttt{DefectNet} moves Bi$_{Cd}$ off its site, whereas the DFT relaxation, which started on site, stayed there. The large ($-1$/$-2$) distortion is therefore a \texttt{DefectNet} prediction that DFT has not yet confirmed.

Defect migration is another property that atomistic simulations and machine learning are used to predict~\cite{rahman2024acsmau}. Using the same weights, we computed climbing-image NEB paths~\cite{henkelman2000} for the nearest-neighbor hop of three cation vacancies in their fully ionized charge states (\textbf{Figure~\ref{fig:beyond}(c)}). The barriers lie between about 0.7~eV and 1.2~eV (V$_{Ag}^{-}$ in Ag$_{2}$CdGeS$_{4}$ lowest, V$_{Cu}^{-}$ in CuGaSeTe highest), and the V$_{Cu}^{-}$ barrier is close to that computed for the Cu vacancy in CuInSe$_{2}$~\cite{oikkonen2013}. To check these barriers, we computed PBEsol DFT NEB paths from the same endpoints for 17 hops in charge states from $-2$ to $+2$. The \texttt{DefectNet} energy barriers agree with DFT with an RMSE of 0.08~eV (\textbf{Figure~\ref{fig:beyond}(d)}), and the largest error is an underestimate for V$_{S}^{2+}$ in CuInS$_{2}$.

\begin{figure*}[p]
\centering
\includegraphics[width=0.84\textwidth]{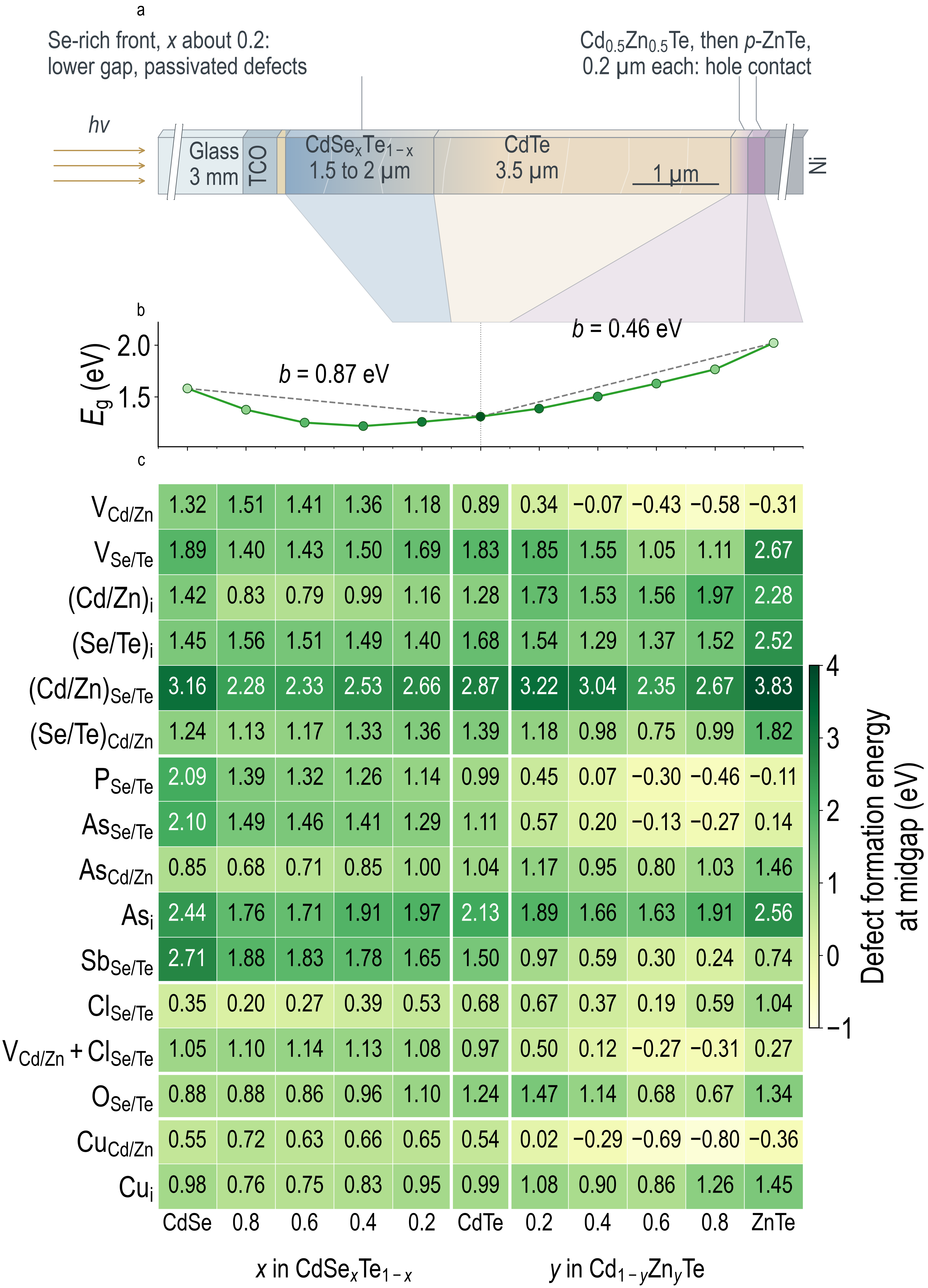}
\caption{Band gaps and defect formation energies from CdSe to CdTe to ZnTe, through Se--Te and Cd--Zn alloys. (a) A CdSe$_{x}$Te$_{1-x}$/CdTe cell with a ZnTe back contact, to scale in depth except the cut glass and Ni contact, with layer thicknesses from Refs.~\citenum{fiducia2019} and \citenum{amin2002}; the shaded bands link each layer to the compositions that sample it. (b) Band gaps and bowing parameters $b$; CdSe$_{x}$Te$_{1-x}$ from the M3GNet band-edge models trained on the HSE06+SOC data of the library, CdTe from HSE06+SOC DFT, and Cd$_{1-y}$Zn$_{y}$Te from HSE06 DFT plus the spin--orbit shift (Methods). (c) \texttt{DefectNet} formation energies at the middle of the band gap in the anion-rich limit (Te-rich; Se-rich for CdSe), in steps of 0.2 in $x$ and $y$, for 16 of the 33 defect classes; each cell is the lowest value over different sites and charge states $+2$ to $-2$.}
\label{fig:alloy}
\end{figure*}

We also computed the $\Gamma$-point force constants of the 216-atom cells of pristine CdSe$_{0.06}$Te$_{0.94}$ and of the complex in its five charge states using finite differences (\textbf{Figure~\ref{fig:beyond}(e,f)}). The highest pristine mode lies at the bulk longitudinal-optical phonon of CdTe~\cite{rowe1974}. At a growth temperature of 900~K, the $-T\Delta S_{vib}$ term~\cite{mosquera2023} moves the (+1/0) and (0/$-1$) levels down by up to about 0.3~eV.

\subsection{Charged defects across CdSe$_{x}$Te$_{1-x}$ and Cd$_{1-y}$Zn$_{y}$Te with \texttt{DefectNet}}\label{sec:alloy}
Next, we considered the alloys CdSe$_{x}$Te$_{1-x}$ and Cd$_{1-y}$Zn$_{y}$Te, for which charged-defect DFT has been limited to a few compositions and a few defects~\cite{xiang2024}. We therefore set up a \texttt{DefectNet} screening from $x = 0$ to 1 and from $y = 0.05$ to 1 in steps of 0.05, 41 compositions in total, each in a 216-atom cubic zinc-blende supercell. The 76 defect types (native defects, the group-V dopants, Cl, O, Cu, and two defect complexes; Methods) are merged in the maps into 33 defect classes (e.g., As$_{Se}$ and As$_{Te}$ into As$_{Se/Te}$). Each defect was placed in up to three local environments, computed in five charge states ($q = +2$ to $-2$), and relaxed from three symmetry-broken starts, giving 101,580 relaxations with the third-stage weights, which need no charge solve. For each defect charge state, the lowest-energy configuration was then relaxed again with the final model, including the QEq head, and these energies give the maps of \textbf{Figure~\ref{fig:alloy}}.

The two alloy series follow the layers of a working cell (\textbf{Figure~\ref{fig:alloy}(a)}), in which the absorber runs from Se-alloyed CdSe$_{x}$Te$_{1-x}$ at the front~\cite{fiducia2019} through CdTe to a ZnTe back contact~\cite{niles1992,amin2002}. Each column of \textbf{Figure~\ref{fig:alloy}(c)} therefore corresponds to the composition at one depth of the cell. The band-gap bowing parameters, 0.87~eV toward CdSe and 0.46~eV toward ZnTe, are close to the experimental values of 0.8~eV quoted by Wei \textit{et al.}~\cite{wei2000} and 0.458~eV reported by Strza{\l}kowski~\cite{strzalkowski2016} (\textbf{Figure~\ref{fig:alloy}(b)}).

At the anion-rich limit, the map in \textbf{Figure~\ref{fig:alloy}(c)} shows three trends; the cation-rich map and the remaining classes at both limits are given in \textbf{Figures~\ref{fig:alloyS}--\ref{fig:alloyS3}}. (1) In CdTe, the lowest midgap formation energies belong to Cu$_{Cd}$, Cl$_{Te}$, Bi$_{Cd}$ (\textbf{Figure~\ref{fig:alloyS3}}), and V$_{Cd}$, all below 0.9~eV, whereas the native donors Cd$_{i}$ and V$_{Te}$ lie higher. (2) Adding Se raises the acceptor energies (e.g., V$_{Cd}$ near the front of the cell), and from $x = 0.2$ onward, Cl on the anion site becomes the lowest-energy single defect. (3) Adding Zn lowers the energy of acceptors at midgap: V$_{Cd/Zn}$, Cu$_{Cd/Zn}$, and P$_{Te}$ fall below zero once about half of the cations are Zn, consistent with the use of Cu-doped ZnTe as a $p$-type back contact~\cite{gessert1994}.

Finally, we used the \texttt{DefectNet} formation energies to model annealing and quenching~\cite{yang2014quench} (\textbf{Figure~\ref{fig:quench}}). The native defects and carriers were first equilibrated at each annealing temperature from (300 to 800)~K. The total concentration of each defect was then fixed, while its charge states and the carriers re-equilibrated at 300~K. Supplementary Note~3 gives the charge-neutrality equations and the details of the model. After an 800~K anneal under Te-rich conditions, the hole density of CdTe is about 30 times that of CdSe$_{0.1}$Te$_{0.9}$. Thus, although Se lowers the band gap, the alloy keeps a lower native hole density after the hotter anneals.

\section{Discussion}
The main question for a user is how far the \texttt{DefectNet} results can be trusted. The answer is clearest for the PBEsol head. With this head, the model reproduces the DFT energies and forces of held-out frames, and it relaxes charged defects from perturbed structures to formation energies and transition levels close to DFT. In addition, its migration barriers agree with the DFT NEB barriers. However, almost all benchmark charge states are also part of the training set. Therefore, these results show how well the model recovers known DFT minima, and compositions outside the training set remain to be tested. In comparison, the hybrid-functional heads were trained on fewer frames, and their defect energies were computed on semilocal geometries. For these reasons, we used the PBEsol head for every relaxation, NEB path, and phonon calculation in this work.

We also compared the computed values with experiment wherever measurements are available, and the two agree in most cases. For the bulk properties, the PBEsol lattice constants lie within 1.5~\% of the diffraction values, and the HSE06+SOC band gaps lie within about 0.25~eV of the measured gaps except for ZnS (\textbf{Table~\ref{tab:bench}}). In addition, the computed band-gap bowing toward CdSe and ZnTe matches the measured bowing~\cite{wei2000,strzalkowski2016}. Likewise, adding Se lowers the gap of CdSe$_{x}$Te$_{1-x}$ below that of CdTe. In particular, the computed gap falls by up to 0.10~eV, which is close to the measured fall of 0.10~eV, from 1.50~eV in CdTe to 1.40~eV~\cite{lingg2018}. However, the lowest gap is computed near $x = 0.5$, while it is measured at $x = 0.3$.

For the defect levels in CdTe, the PBEsol acceptor levels of As$_{Te}$ (0.08~eV) and Cu$_{Cd}$ (0.15~eV) match the measured 0.09~eV~\cite{ablekim2017} and about 0.15~eV~\cite{kuciauskas2015}. Similarly, the HSE06+SOC ($-$/$2-$) level of V$_{Cd}$ (0.38~eV) lies between the measured values of 0.23 and (0.43 to 0.47)~eV quoted in Refs.~\citenum{wei2000} and \citenum{shepidchenko2015}. Sb$_{Te}$ is the exception, at 0.19~eV against the measured 0.06~eV~\cite{mccandless2018}. For the \texttt{DefectNet} results, the highest $\Gamma$-point mode of pristine CdSe$_{0.06}$Te$_{0.94}$ lies at the measured longitudinal-optical phonon of CdTe~\cite{rowe1974}. Likewise, the anneal--quench model gives $p$-type CdTe after a Te-rich anneal and $n$-type CdTe after a Cd-rich anneal, in agreement with CdTe single crystals quenched from (400 to 550)~$^{\circ}$C after anneals in Te and in Cd~\cite{lyahovitskaya2000}. The computed hole density after the Te-rich anneal is lower than the measured one. This difference may come from the formation entropy, which is absent from the model (Supplementary Note~3).

The same comparison can be made for the \texttt{DefectNet} alloy maps, which follow the doping measured in the end members and in the alloys. For example, in ZnTe at the Te-rich limit, the three defects with the lowest energies at midgap are the acceptors Cu$_{Zn}$, V$_{Zn}$, and P$_{Te}$, and all three have negative formation energies. This result agrees with the observation that ZnTe is a good $p$-type conductor~\cite{zhang1998doping} and can be doped with P up to $2\times10^{19}$~cm$^{-3}$~\cite{perkins1994}. Furthermore, the midgap energy of N on the Te site falls from 2.54~eV in CdTe to 0.91~eV in ZnTe (\textbf{Figure~\ref{fig:alloyS3}}), in line with the measured maximum nitrogen doping, which rises with the Zn content from $10^{17}$~cm$^{-3}$ in CdTe to $10^{20}$~cm$^{-3}$ in ZnTe~\cite{baron1994}. In contrast, in CdSe at the Se-rich limit, the donor Cl$_{Se}$ has the lowest energy and the group-V acceptors on the Se site cost more than 2~eV, which agrees with CdSe being readily doped $n$ type~\cite{zhang1998doping}. In CdSe$_{x}$Te$_{1-x}$, the As$_{Te}$ energy rises by only about 0.2~eV up to $x = 0.2$, in line with the near-50~\% As activation measured in CdTe$_{1-x}$Se$_{x}$ crystals with $x \le 0.2$~\cite{nagaoka2020}. In addition, the Cu$_{Cd}$ and V$_{Cd}$ energies rise with the Se content, in line with the lower hole density measured in Cu-doped CdSe$_{x}$Te$_{1-x}$ films at higher $x$~\cite{lingg2018}. Across the library, the low cost of cation anti-site substitutions in the multinary lattices agrees with the Cu--Zn disorder measured in Cu$_{2}$ZnSnS$_{4}$, whose order--disorder transition lies near 533~K~\cite{scragg2014}. Similarly, the lower defect formation energies at the CBM of the I--III--VI$_{2}$ compounds agree with their poorer $n$-type doping compared with the II--VI compounds~\cite{zhang1998doping}.

Beyond formation energies, \texttt{DefectNet} helps calculate several properties that describe how a defect behaves in a device. For example, the anneal--quench maps give the carrier densities after processing. In addition, the configuration-coordinate diagrams of Bi$_{Cd}$ + Bi$_{Se}$ describe how the lattice responds when a carrier is captured, and its phonons provide the vibrational entropy. A defect can then be better judged from these properties together than from the depth of its transition level alone. However, the capture barriers reported here are lower bounds, since the two curves stay apart over the sampled range of $Q$. Similarly, the anneal--quench maps assume an instant quench and use formation energies without the entropy term.

For materials screening, \texttt{DefectNet} relaxes a charged defect in seconds. Therefore, the charge states and local configurations of many defects can be explored before any DFT calculation, and DFT can be reserved for the defects that the screening selects. In addition, the same weights can be applied to the stable, high-SLME candidates of \textbf{Table~\ref{tab:promising}}. The defects of these compounds lie outside the benchmark. Therefore, we recommend confirming the selected defects with DFT~\cite{tenorio2026ood}. To support such use, the GitHub repository provides the weights and five example notebooks. For II--VI, I--III--VI$_{2}$, and I$_{2}$--II--IV--VI$_{4}$ semiconductors, \texttt{DefectNet} can first screen all candidate defects, which reduces the DFT calculations to the few defects that control the carrier type and density. These targeted DFT results then direct experiments to specific dopants, compositions, and annealing conditions, as the CdSe$_{x}$Te$_{1-x}$ and Cd$_{1-y}$Zn$_{y}$Te maps illustrate. In addition, the computed transition levels help assign the deep levels measured by deep-level transient spectroscopy and photoluminescence~\cite{rahman2026defectleveldb} to specific defects.

In future work, we will extend \texttt{DefectNet} beyond chalcogenides by adding charged-defect data for III--V, oxide, and halide semiconductors to the training library. We will also add hybrid-functional defect relaxations, which the HSE06+SOC head needs to reach the accuracy of the PBEsol head. The same approach can be extended from point defects to charged defects at grain boundaries and interfaces, which limit the voltage of polycrystalline CdTe solar cells.

In summary, we developed \texttt{DefectNet} using a common DFT defect library to connect the structures, energetics, and thermal behavior of charged defects across chalcogenide semiconductors. The results lead to five key observations.
\begin{enumerate}
\item \texttt{DefectNet} takes the total charge as an input through a charge embedding and a QEq head. As a result, one set of weights describes the energy surfaces of all charge states across the three semiconductor families.
\item \texttt{DefectNet} reproduces PBEsol relaxed formation energies and transition levels with RMSEs of 0.34~eV and 0.22~eV.
\item Its charged-vacancy NEB energy barriers match PBEsol DFT with an RMSE of 0.08~eV.
\item For Bi$_{Cd}$ + Bi$_{Se}$, every classical capture barrier along the sampled coordinate exceeds 2.1~eV, and vibrational entropy lowers its (+1/0) and (0/$-1$) levels by up to about 0.3~eV at 900~K. A transition level alone is therefore insufficient to assess a defect.
\item \texttt{DefectNet} relaxes a charged 216-atom supercell in a median of (30 to 36)~s on one GPU, and the entire CdSe$_{x}$Te$_{1-x}$ and Cd$_{1-y}$Zn$_{y}$Te screen took about 1,000 GPU-hours.
\end{enumerate}

\section{Methods}

\subsection*{DFT calculations}
The DFT reference data were generated with the projector augmented-wave method~\cite{blochl1994,kresse1999} in the Vienna Ab initio Simulation Package (VASP)~\cite{kresse1996}, with a plane-wave cutoff of 500~eV and spin polarization. Most defect supercells of more than 100 atoms were sampled at the $\Gamma$ point, the smaller defect supercells with 2$\times$2$\times$2 $k$-point meshes, and the bulk unit cells with denser meshes. The semilocal functionals were PBEsol~\cite{pbesol} and PBE~\cite{pbe1996}, with a Hubbard $U$~\cite{dudarev1998} of 4.5~eV on the Zn $d$ states and 5.0~eV on the In $d$ states for the PBE+U set, and the hybrid calculations used HSE06~\cite{heyd2003,krukau2006}, with spin--orbit coupling for the HSE06+SOC set. Most HSE06+SOC calculations of the II--VI compounds and of In$_{2}$O$_{3}$ used an exact-exchange fraction of 0.31 or 0.32 in place of 0.25. Defect supercells were relaxed at fixed cell shape and volume with the conjugate-gradient algorithm; the I--III--VI$_{2}$ and I$_{2}$--II--IV--VI$_{4}$ defect calculations follow Ref.~\citenum{rahman2026ees}, and the II--VI defect calculations follow Ref.~\citenum{rahman2026pccp}. The bulk properties follow Refs.~\citenum{rahman2025cms} and \citenum{rahman2026ees}.

\subsection*{Defect formation energies and transition levels}
The formation energy of a defect in charge state $q$ is
\begin{multline}
E^{f}(q, E_{F}) = E_{def,q} - E_{pristine} - \sum_{i} n_{i} \mu_{i} \\
+ q(E_{VBM} + E_{F}) + E_{corr}(q),
\end{multline}
where $E_{def,q}$ and $E_{pristine}$ are the energies of the defect and pristine supercells, $n_{i}$ is the number of atoms of species $i$ added ($n_{i} > 0$) or removed ($n_{i} < 0$), $\mu_{i}$ is its chemical potential at the chosen growth limit, $E_{F}$ is the Fermi level measured from the VBM, and $E_{corr}(q)$ is a finite-size correction~\cite{freysoldt2014}. In the relaxation benchmark (\textbf{Figures~\ref{fig:acc} and \ref{fig:ef}}), $E_{corr} = 0$, because DFT and \texttt{DefectNet} are compared on the same uncorrected supercell energies. The alloy screen uses the point-charge image term (Alloy screening). The library records on the website carry an image-charge and potential-alignment correction when a pristine calculation in the same supercell exists, and are otherwise uncorrected, as each record states. The transition level between charge states $q$ and $q'$ is $\varepsilon(q/q') = [E^{f}(q, 0) - E^{f}(q', 0)]/(q' - q)$. A level is shallow within 0.2~eV of the nearer band edge, intermediate between 0.2 and 0.5~eV, and deep at 0.5~eV or more.

\subsection*{Model and fine-tuning}
We used the ionic steps of the bulk and defect relaxations as training frames, and each frame carries its level of theory and total charge as labels. In addition, each frame has a consistent pristine reference and DFT forces below 10~eV/\AA. For validation, 11,175 frames were held out one by one from these relaxations, and 150 of them fail the same filters (DFT forces above 10~eV/\AA, a cell of an elemental or NClO reference phase, or a mislabeled level of theory). The RMSEs of \textbf{Figure~\ref{fig:acc}} and \textbf{Table~\ref{tab:val}} use the remaining frames and force components with two further cuts: the error must lie within five standard deviations of the median, and the DFT and predicted values must lie within $-6$ to $-2$~eV/atom and $-10$ to 10~eV/\AA\ (10,573 frames and 6,126,946 components). \textbf{Table~\ref{tab:valall}} gives the RMSEs over all 11,025 frames, without the five-standard-deviation and range cuts. We used the e3nn implementation~\cite{e3nn2022} in the TACE code~\cite{tace2025} with PyTorch~\cite{pytorch2019}, and the settings of the TECE model~\cite{tece2026}: a cutoff of 6.0~\AA, eight Bessel radial functions, spherical harmonics up to $l = 4$, eight interaction layers with 64 channels, tensor features up to rank 4, and a product basis of correlation order 2. The weights were initialized from TECE~\cite{tece2026,tacehf}, with its fidelity embedding extended to six levels of theory.

From the second stage onward, each stage started from the exponential-moving-average (EMA) weights of the previous stage, and the optimizer was reset at the start of each stage. All stages used AdamW~\cite{adamw2017} with a weight decay of $10^{-8}$, an EMA decay of 0.999, gradient clipping at 10, and one structure per GPU, and frames at levels of theory other than PBEsol carried energy and force weights of 3. The first stage ran 32,000 steps on 300,000 of the training frames with loss weights of 5, 5, and 0.5 on the mean squared errors of the per-atom energy, the forces, and the stress. Its learning rate rose over 1,000 steps to a peak of $10^{-4}$ and followed a cosine schedule~\cite{sgdr2016} down to $10^{-6}$ that restarted every 25,000 steps. The second stage ran 21,700 steps, two epochs of all 520,660 frames, with loss weights of 50, 5, and 0.5 and a learning rate warmed up over 500 steps to $5 \times 10^{-5}$ and decayed by one cosine cycle to $10^{-6}$. The third stage ran 10,000 steps with a peak learning rate of $10^{-5}$ after a 300-step warm-up, decaying to $10^{-6}$, and added the mean squared error of the total cell energy with a weight of 0.01. The fourth stage added the QEq head to the EMA weights of the third stage with its readouts set to zero, such that a neutral cell keeps its third-stage energy, and repeated the third stage with all weights trained. The QEq-only model of \textbf{Table~\ref{tab:val}} was trained in the same way from the third-stage weights, with the interaction blocks given a total charge of zero. The second to fourth stages ran on 48 GPU tiles of four nodes of the Aurora supercomputer. Each timing quoted in this work refers to one NVIDIA A100 GPU of Polaris or one Intel Data Center GPU Max 1550 tile of Aurora. Except for the third-stage weights in \textbf{Table~\ref{tab:val}} (column Embedding) and in the first pass of the alloy screen, and the QEq-only model (column QEq), all results use the final checkpoint of the fourth stage.

\subsection*{Relaxation benchmark}
Each DFT input structure and its pristine cell were rattled with displacements drawn from a Gaussian with a standard deviation of 10~\% of the shortest interatomic distance and relaxed with \texttt{DefectNet} (PBEsol head, charge of the DFT calculation) using the FIRE algorithm~\cite{bitzek2006} in the Atomic Simulation Environment (ASE)~\cite{ase2017} at fixed cell to 0.02~eV/\AA. The \texttt{DefectNet} chemical potentials come from the 334 PBEsol competing phases of the benchmark chemical spaces, each relaxed with \texttt{DefectNet} with a variable cell (0.01~eV/\AA). They are taken at the same reservoir vertex as the DFT value or, for two alloy semiconductors whose \texttt{DefectNet} phases coexist differently, at the nearest vertex. Neither side carries a finite-size correction. For the t-SNE map~\cite{pedregosa2011sklearn} (perplexity 30), the SOAP vectors~\cite{himanen2020dscribe} (cutoff 5~\AA, $n_{\max} = 6$, $l_{\max} = 4$) of the 16 atoms that move most in each DFT relaxation were averaged for each of the 344 DFT- and \texttt{DefectNet}-relaxed cells.

\subsection*{Configuration coordinates, migration paths, and phonons}
All energy-surface calculations used the PBEsol head at the fixed DFT lattice. For the configuration-coordinate diagrams, each charge state was relaxed with the limited-memory Broyden--Fletcher--Goldfarb--Shanno (LBFGS) algorithm in ASE to 0.002~eV/\AA; the $q-1$ state was relaxed both from its own DFT geometry and from the $q$ minimum, and the lower minimum was kept. With the rigid translation removed, the two minima are separated by $\Delta Q = (\sum_{i} m_{i} \Delta r_{i}^{2})^{1/2}$, and both charge states were evaluated from $Q = (-30 \mathrm{\; to\; } 40)$~u$^{1/2}$~\AA\ in steps of 1~u$^{1/2}$~\AA. When the curves do not cross in this range, we report as the capture barrier the lower of the two heights of the initial curve above its minimum at the two ends of the range. This value is a lower bound as long as the curve keeps rising beyond the range, which it does at both ends of every sampled curve. The four levels from these tighter relaxations lie within 0.01~eV of those of \textbf{Figure~\ref{fig:ef}(a)}.

For the migration paths, both vacancy endpoints were built from the pristine supercell with atomic positions relaxed by \texttt{DefectNet} at the DFT lattice and were relaxed with LBFGS, seven images were interpolated with the image-dependent pair potential method~\cite{smidstrup2014}, and the band was relaxed with FIRE to 0.1~eV/\AA\ and then with a climbing image~\cite{henkelman2000} to 0.03~eV/\AA. The DFT NEB paths used Quantum ESPRESSO~\cite{qe2017} with PBEsol, PseudoDojo pseudopotentials~\cite{dojo2018}, cutoffs of 100 and 400~Ry, Marzari--Vanderbilt smearing~\cite{marzari1999} of 0.01~Ry (0.005~Ry for V$_{Cd}^{2-}$), and $k$-point meshes with the smallest number of points $N_{i}$ along each lattice vector of length $a_{i}$ that gives $N_{i}a_{i} \ge 20$~\AA\ (2$\times$2$\times$2 or 2$\times$2$\times$1). The endpoints were relaxed from the \texttt{DefectNet} endpoints to $10^{-3}$~Ry/bohr, and five images, started from the \texttt{DefectNet} path, were relaxed with a climbing image to 0.1~eV/\AA; 17 paths reached this threshold. For the phonons, each cell was relaxed to 0.002~eV/\AA, every atom was displaced by $\pm 0.01$~\AA\ along each Cartesian axis, and the force constants were symmetrized with the acoustic sum rule imposed. The vibrational entropy is $S_{vib} = k_{B} \sum_{j} [x_{j}/(e^{x_{j}}-1) - \ln(1-e^{-x_{j}})]$ with $x_{j} = \hbar\omega_{j}/k_{B}T$ over the $\Gamma$-point modes above 0.1~meV, which leaves out the three translational modes, and $\Delta S_{vib}$ compares cells with the same number of atoms.

\subsection*{Alloy screening}
For each of the 41 compositions, the lowest energy of three random arrangements of the mixed sublattice in the 216-atom zinc-blende supercell, relaxed with a variable cell (0.01~eV/\AA), was taken as the pristine alloy. The defects include all native vacancies, anti-site substitutions, and interstitials, the nearest-neighbor divacancies, N, P, As, Sb, Bi, Cl, O, and Cu on the cation, anion, and interstitial sites, and the V$_{Cd}$+Cl$_{Te}$ and Cu$_{Cd}$+Cu$_{i}$ defect complexes. Each defect was placed in up to three local environments, with the fewest, the median, and the most minority neighbors. Every charge state was started in three ways, either rattled only or with the nearest neighbors of the defect first moved 30~\% inward or outward, and was then relaxed in the pristine-alloy cell to 0.02~eV/\AA\ with the third-stage weights. The start and environment with the lowest formation energy were relaxed again with the final model, as were the pristine alloys and competing phases, in a median of 36~s per relaxation on one Aurora tile.

The chemical potentials were obtained from the \texttt{DefectNet} PBEsol energies of the pristine alloy and its competing phases, with each dopant at the largest chemical potential its own phases allow. We took the HSE06+SOC band edges of CdTe from our DFT calculation of the two-atom cell with a 6$\times$6$\times$6 $k$-point mesh. For CdSe$_{x}$Te$_{1-x}$, we trained two M3GNet models~\cite{m3gnet} on the HSE06+SOC band gaps and VBM energies of 6,682 library calculations, with test mean absolute errors of 0.22~eV for the gap and 0.17~eV for the VBM. We then raised all predicted VBMs by 0.16~eV, the mean offset between the predicted and DFT VBMs on the 12 Cd--Se--Te cells of the library with HSE06+SOC data. For Cd$_{1-y}$Zn$_{y}$Te, we used the library HSE06 values plus the spin--orbit shift. The charged cells carry the point-charge image correction $E_{corr} = q^{2}e^{2}\alpha_{M}/(8\pi\varepsilon_{0}\varepsilon L)$, with $\alpha_{M}$ the Madelung constant of the cubic supercell of edge $L$ and the dielectric constant $\varepsilon$ interpolated between the end members, without a potential-alignment term.

\section*{Data availability}
The \texttt{DefectNet} library can be browsed at \url{\siteurl}. The DFT reference energies, chemical potentials, band edges, and structures behind the example notebooks are provided as Apache Arrow tables in the GitHub repository, and the 520,660 training and 11,175 validation frames are provided in its \texttt{data-v1.0} release.

\section*{Code availability}
The \texttt{DefectNet} source code, the trained weights (\texttt{DefectNet-v1.0.pt}, release v1.0), and example Jupyter notebooks for the relaxation benchmark, the formation energies, the configuration-coordinate diagrams, the charged-vacancy NEB paths, and the phonons are available at \url{\repourl}.

\section*{Acknowledgements}
This material is based upon work supported by the U.S. Department of Energy's Office of Energy Efficiency and Renewable Energy (EERE) under the Solar Energy Technologies Office (SETO) Award Number DE-0009332. Funding for this work was also provided by the Alliance for Sustainable Energy, LLC, Managing and Operating Contractor for the National Laboratory of the Rockies for the U.S. DOE, and was supported in part by EERE under SETO Award Number 37989. A.M.-K. additionally acknowledges funding from the 2025 U.S. Defense Advanced Research Projects Agency (DARPA) Young Faculty Award. This research used resources of the Argonne Leadership Computing Facility (Crux, Polaris, and Aurora), which is a U.S. Department of Energy Office of Science User Facility operated under contract DE-AC02-06CH11357. This work utilized the Anvil cluster at Purdue through allocations MAT260059 and MAT260074 from the Advanced Cyberinfrastructure Coordination Ecosystem: Services \& Support (ACCESS) program, which is supported by the U.S. National Science Foundation grants 2138259, 2138286, 2138307, 2137603, and 2138296. We thank Zemin Xu, Wenbo Xie, and P. Hu for making the TACE code and the TECE checkpoint publicly available. Certain equipment, instruments, software, or materials are identified in this paper in order to specify the experimental procedure adequately. Such identification is not intended to imply recommendation or endorsement of any product or service by NIST, nor is it intended to imply that the materials or equipment identified are necessarily the best available for the purpose.

\section*{Author contributions}
M.H.R. and A.M.-K. conceived the study. M.H.R. curated the DFT library, developed the \texttt{DefectNet} software, performed the training, formal analysis, and validation, and wrote the main manuscript text. Y.Y. performed simulations and contributed to the methodology. B.D. contributed to the investigation, methodology, and software use. A.M.-K. contributed to the formal analysis, investigation, methodology, software, and figures, acquired the funding and resources, and administered and supervised the project. B.D. and A.M.-K. reviewed and edited the manuscript. All authors reviewed the manuscript.

\section*{Competing interests}
The authors declare no competing interests.

\bibliographystyle{apsrev4-2}
\bibliography{reference}

\onecolumngrid
\clearpage
\begin{center}
{\Large\bfseries Supplementary information for}\\[6pt]
{\Large\bfseries A machine-learned potential for charged defects in chalcogenide semiconductors}\\[14pt]
{\large Md~Habibur~Rahman$^{1,\ast}$, Yi~Yang$^{1}$, Brian~DeCost$^{2}$, and Arun~Mannodi-Kanakkithodi$^{1,\ast}$}\\[6pt]
{\itshape $^{1}$School of Materials Engineering, Purdue University, West Lafayette, Indiana 47907, USA}\\[2pt]
{\itshape $^{2}$Materials Measurement Laboratory, National Institute of Standards and Technology, Gaithersburg, Maryland 20899, USA}\\[4pt]
{\small $^{\ast}$Corresponding authors: \href{mailto:imd.habiburrahman@gmail.com}{imd.habiburrahman@gmail.com}, \href{mailto:amannodi@purdue.edu}{amannodi@purdue.edu}}
\end{center}
\vspace{4pt}
\setcounter{figure}{0}
\renewcommand{\thefigure}{S\arabic{figure}}
\renewcommand{\theHfigure}{S\arabic{figure}}
\setcounter{table}{0}
\renewcommand{\thetable}{S\arabic{table}}
\renewcommand{\theHtable}{S\arabic{table}}
\setcounter{equation}{0}
\renewcommand{\theequation}{S\arabic{equation}}
\renewcommand{\theHequation}{S\arabic{equation}}
\renewcommand{\citenumfont}[1]{S#1}
\makeatletter
\renewcommand\NAT@sort@cites[1]{%
  \let\NAT@cite@list\@empty
  \@for\@citeb:=#1\do{\expandafter\NAT@star@cite\@citeb\@@}%
  \@ifnum{\NAT@sort>\z@}{\expandafter\NAT@sort@cites@\expandafter{\NAT@cite@list}}{}%
}
\makeatother

\section*{Supplementary Note 1: the library, the website, and the DFT reference data}
\begin{figure}[!htbp]
\centering
\includegraphics[width=\textwidth]{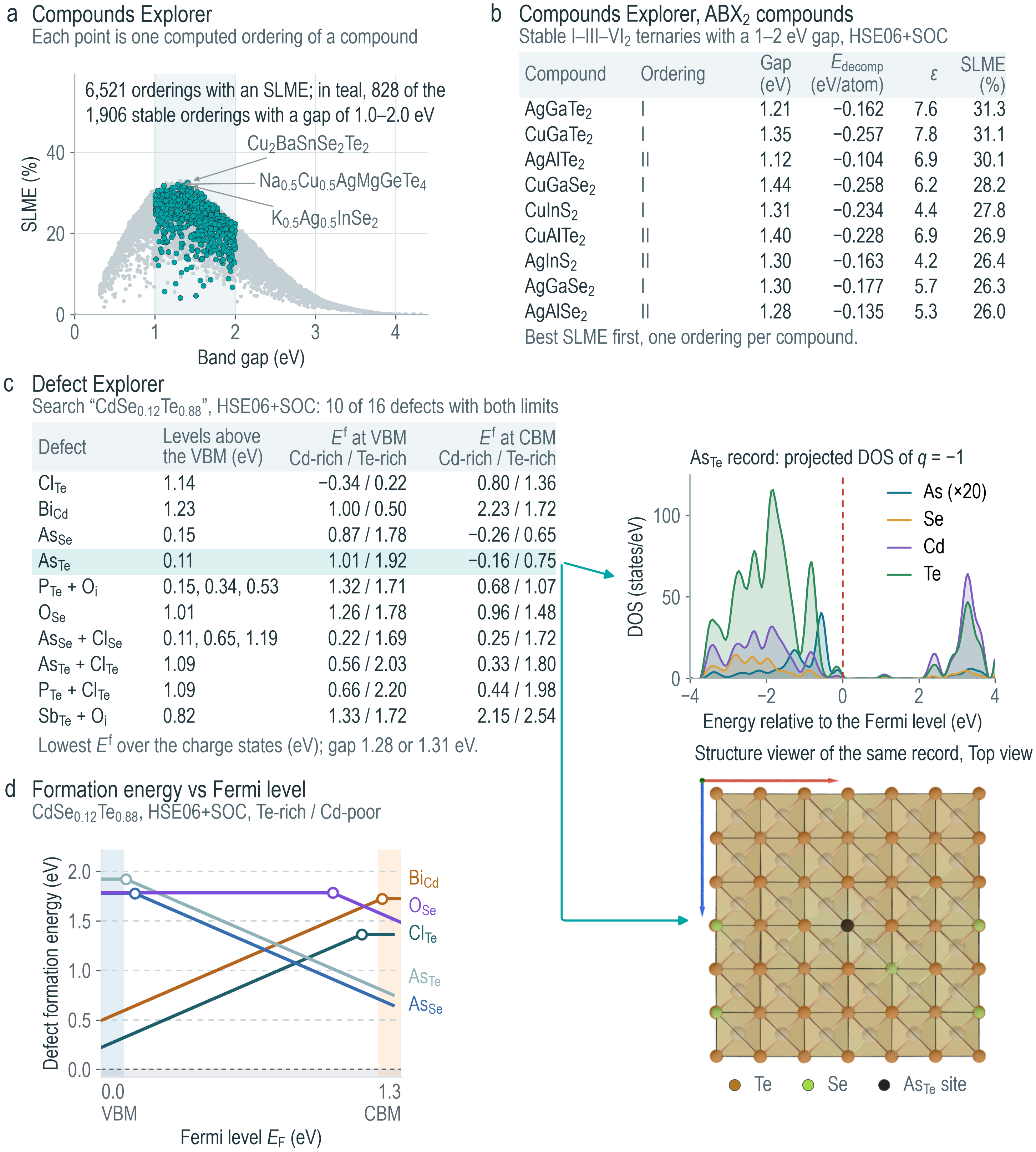}
\caption{The \texttt{DefectNet} website, redrawn from its published DFT data. (a) SLME against the HSE06+SOC band gap for 6,521 orderings; teal marks the 828 stable orderings with gaps of (1.0 to 2.0)~eV. (b) The nine I--III--VI$_{2}$ compounds with the highest SLMEs in this window. (c) The 10 defects of CdSe$_{0.12}$Te$_{0.88}$ (HSE06+SOC) with the lowest formation energy at midgap, with the As$_{Te}$ record open: its projected density of states ($q = -1$, As scaled by 20) and supercell (page screenshot, As in black). (d) Formation energy against the Fermi level for the five point defects of (c), Te-rich; open circles mark the transition levels.}
\label{fig:website}
\end{figure}

The \texttt{DefectNet} website (\url{\siteurl}) has two views (\textbf{Figure~\ref{fig:website}}). The Compounds Explorer plots every ordering by its band gap and SLME, and its filters select, e.g., the 828 stable orderings with HSE06+SOC gaps of (1.0 to 2.0)~eV (e.g., AgGaTe$_{2}$, CuGaTe$_{2}$, and CuGaSe$_{2}$). As expected from the Shockley--Queisser limit~\cite{si-sq1961}, the SLME peaks near 1.3~eV. The Defect Explorer lists, for a chosen compound and level of theory, every defect with its class, its in-gap levels, and its lowest formation energies, and plots each formation energy against the Fermi level. Each record also shows the projected density of states and the supercell, and stores its defect and pristine calculations and chemical potentials. Therefore, every value can be traced to its DFT references.

Among the bulk properties (\textbf{Figure~\ref{fig:library}}), the II--VI compounds have the lowest formation energies (median $-0.85$ against $-0.63$~eV/atom for both multinary families), whereas the two multinary families have similar dielectric constants and SLMEs. Cu$_{2}$ZnSnS$_{4}$ is stable by $-0.22$~eV/atom, whereas Cu$_{2}$Ca$_{0.5}$Cd$_{0.5}$SnS$_{4}$ is stable by only $-0.04$~eV/atom.

\textbf{Table~\ref{tab:bench}} compares the DFT reference data with experiment and earlier calculations. The PBEsol lattice constants lie within 1.5~\% of the measured values. The HSE06+SOC gaps lie (0.06 to 0.25)~eV below the measured gaps, except for ZnS (about 0.4~eV, against about 0.2~eV in HSE06 without SOC~\cite{si-gopal2015}) and Cu$_{2}$ZnSnS$_{4}$ (0.04~eV above). The PBEsol gaps, in contrast, are (0.9 to 1.6)~eV too small. Therefore, \textbf{Table~\ref{tab:bench}(b)} gives the HSE06+SOC levels where they exist, next to the PBEsol levels. The shallow acceptors agree with experiment to within about 0.1~eV (e.g., As$_{Te}$ at 0.08 to 0.19~eV against 88~meV~\cite{si-ablekim2017}, and Cu$_{Cd}$ at 0.08 to 0.15~eV against 0.15~eV~\cite{si-kuciauskas2015}). Sb$_{Te}$ (0.19~eV) lies between the measured 57~meV and the calculated 0.23~eV~\cite{si-mccandless2018}. The largest difference is for V$_{Zn}$ in ZnTe, 0.27~eV below the value of Chan \textit{et al.}, who found a localized hole polaron~\cite{si-chan2009}.

In CdTe at the HSE06+SOC level, Cl$_{Te}$ is the lowest-energy defect near the VBM ($-0.20$~eV, Cd-rich), and thus Cl donors compensate $p$-type doping, whereas V$_{Cd}$ is the lowest near the CBM (0.01~eV, Te-rich). Its (0/$-$) and ($-$/$2-$) levels, at 0.14 and 0.38~eV, bracket the negative-$U$ (0/$2-$) level of Kavanagh \textit{et al.} at 0.35~eV~\cite{si-kavanagh2021}; in our calculation, however, $q = -1$ is stable between them. In CdSe$_{0.12}$Te$_{0.88}$ (\textbf{Figure~\ref{fig:website}(c,d)}), Cl$_{Te}$ and Bi$_{Cd}$ are the lowest donors near the VBM, whereas the shallow acceptors As$_{Te}$ and As$_{Se}$ cost about 1.9~eV near the VBM and about 0.7~eV near the CBM. Cl donors could therefore compensate As doping in this alloy, as they do in CdTe.

\section*{Supplementary Note 2: \texttt{DefectNet} architecture}
All components are those of TECE~\cite{si-tece2026}, as implemented in the TACE code~\cite{si-tace2025} (\textbf{Figure~\ref{fig:arch}}). Each element is embedded into 64 channels, to which a 64-channel embedding of the total charge $q$ is added. Each edge is described by eight spherical Bessel functions of its length~\cite{si-dimenet2020}, the embeddings of its two atoms, and spherical harmonics of its direction up to $l = 4$; a radial network turns these into edge weights, with a smooth cutoff at 6.0~\AA. The eight interaction blocks alternate: the odd blocks use a Clebsch--Gordan tensor product, whereas the even blocks use SO(2) convolutions~\cite{si-so2conv2023} ($|m| \le 4$) with radial rotary attention. Each block forms a product basis of correlation order 2, and every block after the first adds a residual connection. Since each block passes information one cutoff further, an atom can feel every atom of the supercell. Finally, the readout head of the chosen level of theory maps each atomic feature to an atomic energy, and their sum gives the short-range energy $E_{TACE}$.

The QEq head~\cite{si-ghasemi2015,si-ko2021} adds the electrostatic energy of atomic charges over the periodic cell. Two linear readouts (1,040 parameters in total) give an electronegativity $\chi_{i}$ and a hardness $J_{i} = 2 + softplus(\cdot)$~eV/$e^{2}$ for each atom. The atomic charges minimize $E_{QEq} = \sum_{i}(\chi_{i} q_{i} + \tfrac{1}{2} J_{i} q_{i}^{2}) + E_{Coul}$ with $\sum_{i} q_{i} = q$, which is one linear system. $E_{Coul}$ is the reciprocal-space energy of Gaussian charges of 1.0~\AA\ width, without the $k = 0$ term (a uniform neutralizing background). The forces and the stress are derivatives of $E = E_{TACE} + E_{QEq}$ through the charge solve. Therefore, they are consistent with the predicted energy.

\section*{Supplementary Note 3: anneal--quench carrier densities}
\begin{figure}[!htbp]
\centering
\includegraphics[width=\textwidth]{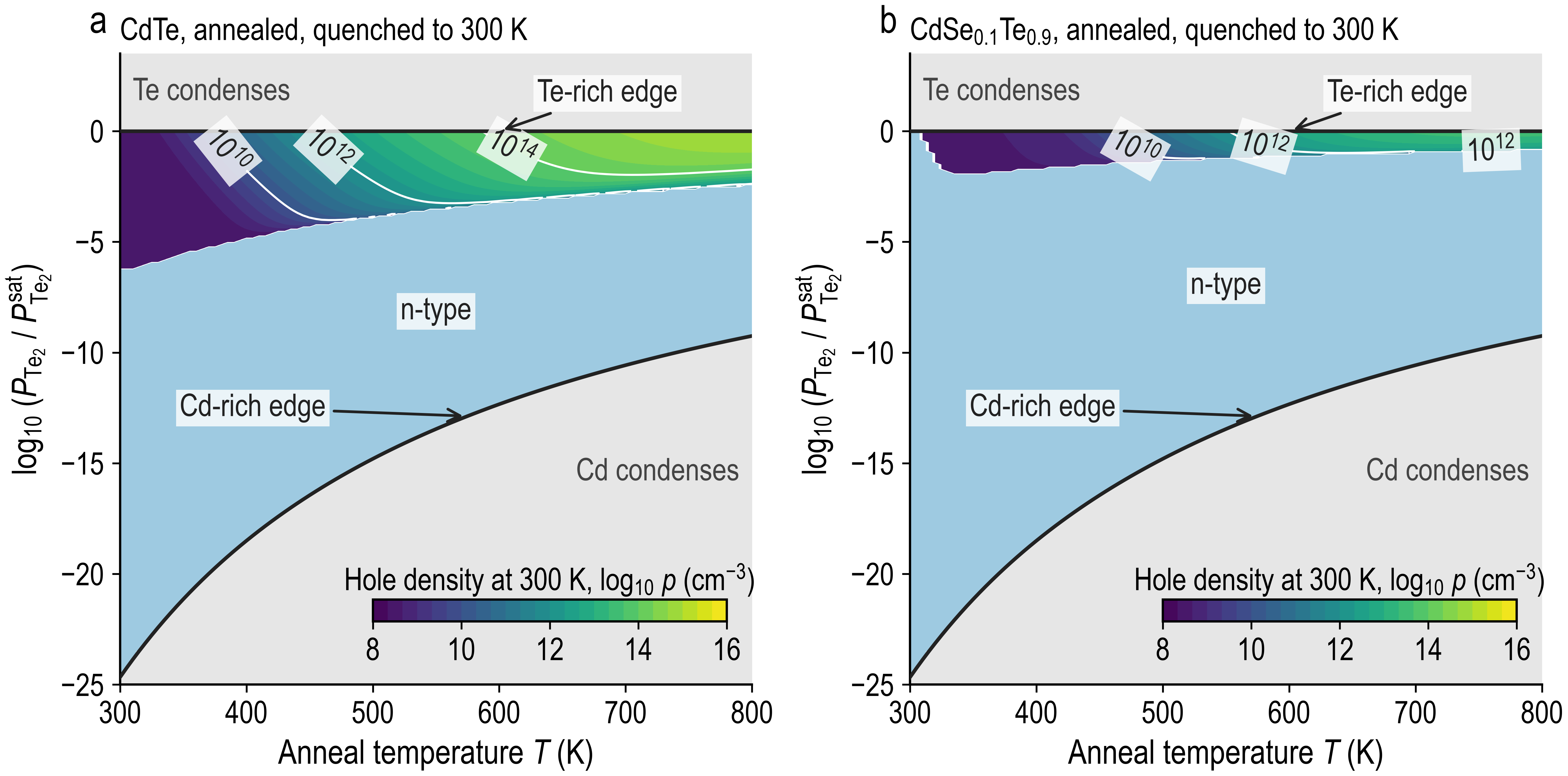}
\caption{Native hole density at 300~K after annealing and quenching for (a) CdTe and (b) CdSe$_{0.1}$Te$_{0.9}$, from \texttt{DefectNet} (PBEsol head) charge-state formation energies. The total amount of each defect is equilibrated at each anneal temperature and Te$_{2}$ pressure and then frozen, while the charge states and carriers re-equilibrate at 300~K. Contours are in cm$^{-3}$; blue marks $n>p$, gray marks conditions outside the bounds, and arrows mark the Te-rich and Cd-rich edges. The pressure is normalized to saturation over Te at the same temperature.}
\label{fig:quench}
\end{figure}

The pristine cells, competing phases, and native defects of CdTe and CdSe$_{0.1}$Te$_{0.9}$ come from the QEq-head relaxations of the alloy screen (\textbf{Figure~\ref{fig:quench}}), with the lower of the two tetrahedral sites for each interstitial. Formation energies were interpolated between the anion-poor and anion-rich vertices, and the alloy was treated as a metastable composition bounded by its decomposition products. We expressed this path as a relative Te$_{2}$ pressure, $\log_{10}(P_{Te_2}/P_{Te_2}^{sat})=2\Delta\mu_{Te}/(k_{B}T\ln10)$, referenced to elemental Te. We sampled 101 annealing temperatures from 300 to 800~K and 251 pressure ratios from $10^{-25}$ to 1.

At each annealing temperature $T$ and Te$_{2}$ pressure, the concentration of defect $D$ in charge state $q$ and the electron and hole densities were
\begin{equation}
c_{Dq}=N_{D}\exp\!\left[-\frac{E^{f}_{Dq}(E_{F})}{k_{B}T}\right],\qquad
n=N_{c}\,F_{1/2}\!\left(\frac{E_{F}-E_{g}}{k_{B}T}\right),\qquad
p=N_{v}\,F_{1/2}\!\left(-\frac{E_{F}}{k_{B}T}\right),
\label{eq:conc}
\end{equation}
where $N_{D}$ is the site density (unit degeneracy), $E_{F}$ is measured from the VBM, $E_{g}$ is the band gap, $F_{1/2}$ is the normalized Fermi--Dirac integral, and $N_{c}=N_{v}=2.5\times10^{19}(T/300)^{3/2}$~cm$^{-3}$. The Fermi level was obtained from charge neutrality,
\begin{equation}
p-n+\sum_{D,q}q\,c_{Dq}=0.
\label{eq:neutral}
\end{equation}
Then, following Yang \textit{et al.}~\cite{si-yang2014quench}, the total concentration of each defect, $C_{D}=\sum_{q}c_{Dq}(T)$, was fixed and redistributed over its charge states at $T_{0}=300$~K,
\begin{equation}
c_{Dq}(T_{0})=C_{D}\,\frac{\exp[-E^{f}_{Dq}(E_{F})/(k_{B}T_{0})]}{\sum_{q'}\exp[-E^{f}_{Dq'}(E_{F})/(k_{B}T_{0})]},
\label{eq:quench}
\end{equation}
and Eq.~(\ref{eq:neutral}) was solved again at $T_{0}$ with the carrier densities of Eq.~(\ref{eq:conc}). The model leaves out formation entropy, cooling rate, and diffusion. Under Te-rich conditions, the CdTe hole density rises from $10^{14}$ to $10^{15}$~cm$^{-3}$ between 600 and 800~K anneals, whereas that of CdSe$_{0.1}$Te$_{0.9}$ stays about 30 times lower; under Cd-rich conditions, both are $n$-type.

\begin{table}[!htbp]
\centering
\caption{Known absorbers and selected candidates in the library, all at HSE06+SOC. $E_{g}$, SLME, and the decomposition energy $\Delta H_{d}$ (negative is stable) refer to the listed ordering: I, chalcopyrite type (I--III--VI$_{2}$) or kesterite type (I$_{2}$--II--IV--VI$_{4}$); II, CuAu type or stannite type. The candidates are stable, have gaps of (1.0 to 2.0)~eV and have high SLMEs.}
\label{tab:promising}
\begin{ruledtabular}
\footnotesize\renewcommand{\arraystretch}{1.05}
\begin{tabular}{@{}p{4.6cm}cccc@{}}
Compound & Ordering & $E_{g}$ (eV) & SLME (\%) & $\Delta H_{d}$ (eV/atom) \\
\hline
\multicolumn{5}{@{}l}{\textit{Known absorbers}}\\
CuGaSe$_{2}$ & I & 1.44 & 28.2 & $-0.258$ \\
CuInS$_{2}$ & I & 1.31 & 27.8 & $-0.234$ \\
Cu$_{2}$ZnSnS$_{4}$ & I & 1.56 & 27.2 & $-0.217$ \\
\multicolumn{5}{@{}l}{\textit{Candidates}}\\
K$_{0.5}$Ag$_{0.5}$AlSeTe & II & 1.15 & 30.6 & $-0.019$ \\
Cu$_{2}$ZnGeS$_{2}$SeTe & I & 1.14 & 30.4 & $-0.070$ \\
Ag$_{2}$MgGeTe$_{4}$ & I & 1.04 & 30.3 & $-0.116$ \\
AgAlTe$_{2}$ & II & 1.12 & 30.1 & $-0.104$ \\
Cu$_{2}$MgSnS$_{2}$Se$_{2}$ & I & 1.33 & 29.7 & $-0.085$ \\
CuAl$_{0.5}$In$_{0.5}$Se$_{2}$ & I & 1.41 & 29.6 & $-0.142$ \\
Cu$_{2}$ZnSn$_{0.5}$Zr$_{0.5}$S$_{2}$Se$_{2}$ & II & 1.52 & 29.0 & $-0.007$ \\
Cu$_{2}$MgSnS$_{3}$Se & I & 1.25 & 28.6 & $-0.083$ \\
Cu$_{2}$Ca$_{0.5}$Cd$_{0.5}$SnS$_{4}$ & I & 1.52 & 27.3 & $-0.043$ \\
\end{tabular}
\end{ruledtabular}
\end{table}

\begin{table}[!htbp]
\centering
\caption{Comparison of the library DFT data with experiment and earlier calculations. (a) Lattice constants (\AA) and band gaps (eV). The experimental lattice constants are room-temperature diffraction values, and the experimental gaps are compiled values for II--VI~\cite{si-vukmirovic2021,si-gopal2015}, room-temperature ellipsometry for I--III--VI$_{2}$, and the 10~K value for Cu$_{2}$ZnSnS$_{4}$. Other DFT gaps are PBE/HSE06 without SOC~\cite{si-vukmirovic2021,si-gopal2015} and HSE06 for Cu$_{2}$ZnSnS$_{4}$~\cite{si-ratz2022}. ZB, zinc blende; CH, chalcopyrite; KS, kesterite; LDA, local density approximation. (b) Transition levels (eV above the VBM) from the library at HSE06+SOC (HS) or PBEsol (PS) accuracy. A dash marks an unavailable value. $^{a}$CuGa$_{1-x}$In$_{x}$X$_{2}$ crystals with small $x$. $^{b}$As quoted in Ref.~\citenum{si-mccandless2018}. $^{c}$Shallow donor level 0.21~eV (this work, relative to the 1.30~eV gap of the 216-atom pristine supercell) and 0.15~eV (Ref.~\citenum{si-orellana2019}, gap 1.44~eV) below the calculated CBM. $^{d}$Measured values as quoted in these calculation papers. $^{e}$PBEsol gaps of the 288-atom pristine supercells; for CuGaSe$_{2}$ and CuInSe$_{2}$ they reverse the measured order and are used in no comparison.}
\label{tab:bench}
\begin{ruledtabular}
\footnotesize\renewcommand{\arraystretch}{1.22}
\begin{tabular}{@{}lcccccc@{}}
\multicolumn{7}{@{}l}{\textit{(a) Bulk}}\\
Compound & $a$, $c$ expt. & $a$, $c$ PBEsol & $E_{g}$ expt. & $E_{g}$ PBEsol & $E_{g}$ HSE06+SOC & $E_{g}$ other DFT \\
\hline
CdSe (ZB) & 6.08~\cite{si-vukmirovic2021} & 6.10 & 1.68~\cite{si-vukmirovic2021} & 0.47 & -- & 0.61/1.53 \\
ZnTe (ZB) & 6.09~\cite{si-vukmirovic2021} & 6.08 & 2.27~\cite{si-vukmirovic2021} & 1.22 & 2.02 & 1.28/2.19 \\
ZnSe (ZB) & 5.67~\cite{si-vukmirovic2021} & 5.64 & 2.72~\cite{si-vukmirovic2021} & 1.23 & 2.48 & 1.29/2.32 \\
ZnS (ZB) & 5.41~\cite{si-gopal2015} & 5.35 & 3.7~\cite{si-gopal2015} & 2.10 & 3.29 & 2.23/3.49 \\
CuInSe$_{2}$ (CH) & 5.78, 11.62~\cite{si-souilah2010} & 5.76, 11.60 & 1.04~\cite{si-alonso2001} & 0.48$^{e}$ & 0.85 & -- \\
CuGaSe$_{2}$ (CH) & 5.62, 11.03~\cite{si-souilah2010} & 5.55, 11.16 & 1.65$^{a}$~\cite{si-alonso2001} & 0.15$^{e}$ & 1.44 & -- \\
CuInS$_{2}$ (CH) & 5.52, 11.13~\cite{si-abrahams1973} & 5.49, 11.06 & 1.53~\cite{si-alonso2001} & 0.59 & 1.31 & -- \\
CuGaS$_{2}$ (CH) & 5.35, 10.47~\cite{si-abrahams1973} & 5.27, 10.53 & 2.41$^{a}$~\cite{si-alonso2001} & 0.85 & 2.35 & -- \\
Cu$_{2}$ZnSnS$_{4}$ (KS) & 5.44, 10.85~\cite{si-lafond2014} & 5.38, 10.75 & 1.52~\cite{si-kask2011} & 0.14 & 1.56 & 1.32 \\
Cu$_{2}$ZnSnSe$_{4}$ (KS) & 5.70, 11.34~\cite{si-choubrac2015} & 5.67, 11.32 & -- & 0.12 & -- & -- \\
\hline
\multicolumn{7}{@{}l}{\textit{(b) Defect levels}}\\
Compound & Defect & Transition & Expt. & This work & \multicolumn{2}{c}{Other DFT} \\
\hline
CdTe & V$_{Cd}$ & (0/$-$) & -- & 0.14 (HS), 0.05 (PS) & \multicolumn{2}{c}{\begin{tabular}[t]{@{}c@{}}0.12 (LDA)~\cite{si-wei2000}\\0.38 (HSE06)~\cite{si-shepidchenko2015}\end{tabular}} \\
CdTe & V$_{Cd}$ & ($-$/$2-$) & \begin{tabular}[t]{@{}c@{}}0.23$^{d}$~\cite{si-wei2000}\\0.43--0.47$^{d}$~\cite{si-shepidchenko2015}\end{tabular} & 0.38 (HS), 0.24 (PS) & \multicolumn{2}{c}{\begin{tabular}[t]{@{}c@{}}0.27 (LDA)~\cite{si-wei2000}\\0.44 (HSE06)~\cite{si-shepidchenko2015}\end{tabular}} \\
CdTe & V$_{Cd}$ & (0/$2-$) & -- & 0.26 (HS) & \multicolumn{2}{c}{0.35 (HSE(34.5~\%)+SOC)~\cite{si-kavanagh2021}} \\
CdTe & As$_{Te}$ & (0/$-$) & 0.09~\cite{si-ablekim2017} & 0.19 (HS), 0.08 (PS) & \multicolumn{2}{c}{0.10 (hybrid)~\cite{si-ablekim2017}} \\
CdTe & Sb$_{Te}$ & (0/$-$) & 0.06~\cite{si-mccandless2018} & 0.19 (PS) & \multicolumn{2}{c}{0.23 (DFT)$^{b}$~\cite{si-mccandless2018}} \\
CdTe & Cu$_{Cd}$ & (0/$-$) & 0.15~\cite{si-kuciauskas2015} & 0.08 (HS), 0.15 (PS) & \multicolumn{2}{c}{0.14 (LDA)~\cite{si-wei2000}} \\
CdTe & Cl$_{Te}$ & (+/0) & -- & 1.09 (HS)$^{c}$ & \multicolumn{2}{c}{1.29 (HSE06)$^{c}$~\cite{si-orellana2019}} \\
ZnTe & V$_{Zn}$ & ($-$/$2-$) & -- & 0.14 (HS), 0.26 (PS) & \multicolumn{2}{c}{0.41 (corrected GGA)~\cite{si-chan2009}} \\
\end{tabular}
\end{ruledtabular}
\end{table}

\begin{table}[!htbp]
\centering
\caption{Energy and force RMSEs and mean absolute errors (MAEs) of the final \texttt{DefectNet} model on all 11,025 validation frames (6,151,140 force components), without the five-standard-deviation and range cuts, next to the 10,573 frames of Table~\ref{tab:val} that pass them.}
\label{tab:valall}
\begin{ruledtabular}
\footnotesize\renewcommand{\arraystretch}{1.22}
\begin{tabular}{@{}lrccccrcccc@{}}
 & \multicolumn{5}{c}{All frames} & \multicolumn{5}{c}{Table~\ref{tab:val} frames} \\
 & & \multicolumn{2}{c}{$E$ (meV/atom)} & \multicolumn{2}{c}{$F$ (meV/\AA)} & & \multicolumn{2}{c}{$E$ (meV/atom)} & \multicolumn{2}{c}{$F$ (meV/\AA)} \\
Level of theory & Frames & RMSE & MAE & RMSE & MAE & Frames & RMSE & MAE & RMSE & MAE \\
\hline
PBEsol & 8,164 & 2.6 & 1.0 & 15.2 & 8.4 & 7,761 & 2.3 & 1.0 & 12.7 & 8.0 \\
PBE & 981 & 6.6 & 4.4 & 24.7 & 13.4 & 980 & 6.4 & 4.4 & 18.1 & 12.1 \\
HSE06 (PBE geom.) & 872 & 7.5 & 4.1 & 39.8 & 18.4 & 870 & 5.7 & 3.9 & 22.2 & 15.2 \\
HSE06 (PBEsol geom.) & 609 & 12.0 & 8.5 & 35.8 & 14.8 & 583 & 10.9 & 8.1 & 20.5 & 11.9 \\
HSE06+SOC (PBEsol geom.) & 167 & 51.0 & 15.1 & 56.1 & 19.5 & 148 & 10.8 & 7.8 & 22.0 & 13.5 \\
PBE+U & 232 & 16.6 & 14.6 & 32.9 & 17.3 & 231 & 16.4 & 14.5 & 22.0 & 14.8 \\
\hline
Neutral & 3,038 & 14.1 & 4.2 & 20.1 & 8.8 & 2,927 & 6.9 & 3.6 & 13.6 & 8.1 \\
Charged & 7,987 & 4.0 & 1.8 & 18.2 & 9.4 & 7,646 & 4.0 & 1.8 & 13.9 & 8.8 \\
All & 11,025 & 8.2 & 2.5 & 18.6 & 9.3 & 10,573 & 5.0 & 2.3 & 13.9 & 8.7 \\
\end{tabular}
\end{ruledtabular}
\end{table}

\begin{figure}[!htbp]
\centering
\includegraphics[width=\textwidth]{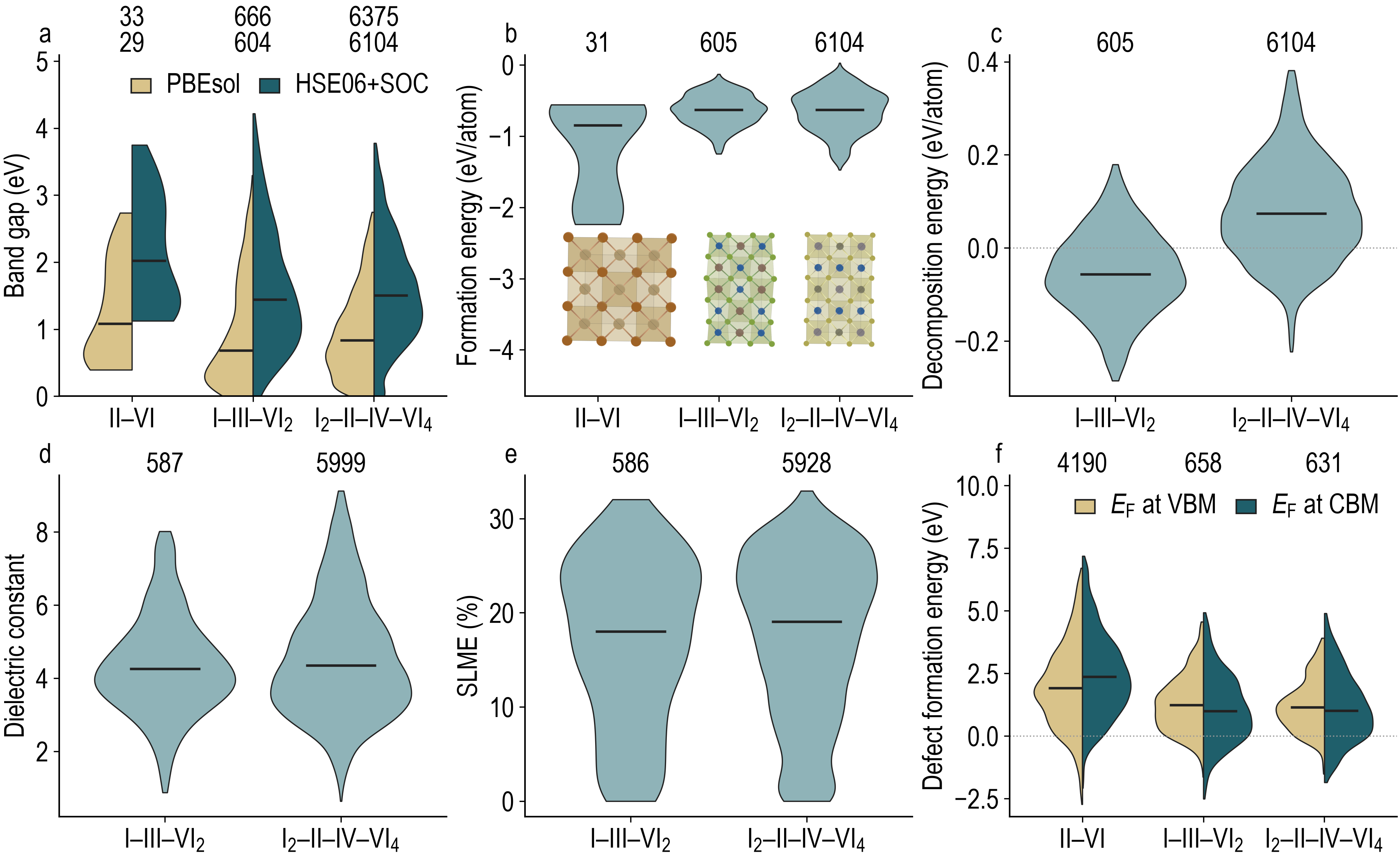}
\caption{Bulk and defect properties of the three families, from the DFT data of the library. (a) Band gap, PBEsol (left half) and HSE06+SOC (right half). (b) Formation energy, with the structure of each family inset. (c) Decomposition energy per atom. (d) Dielectric constant. (e) SLME. Panels (b)--(e) are HSE06+SOC values. (f) Lowest defect formation energy over the charge states with the Fermi level at the VBM (left half) and at the CBM (right half), over all limits and levels of theory. In (a)--(e) each ordering is one value and in (f) each defect--limit pair is one value; bars mark medians and numbers give counts. The violin plots stop at 1.5 times the interquartile range beyond the first and third quartiles.}
\label{fig:library}
\end{figure}

\begin{figure}[!htbp]
\centering
\includegraphics[width=\textwidth]{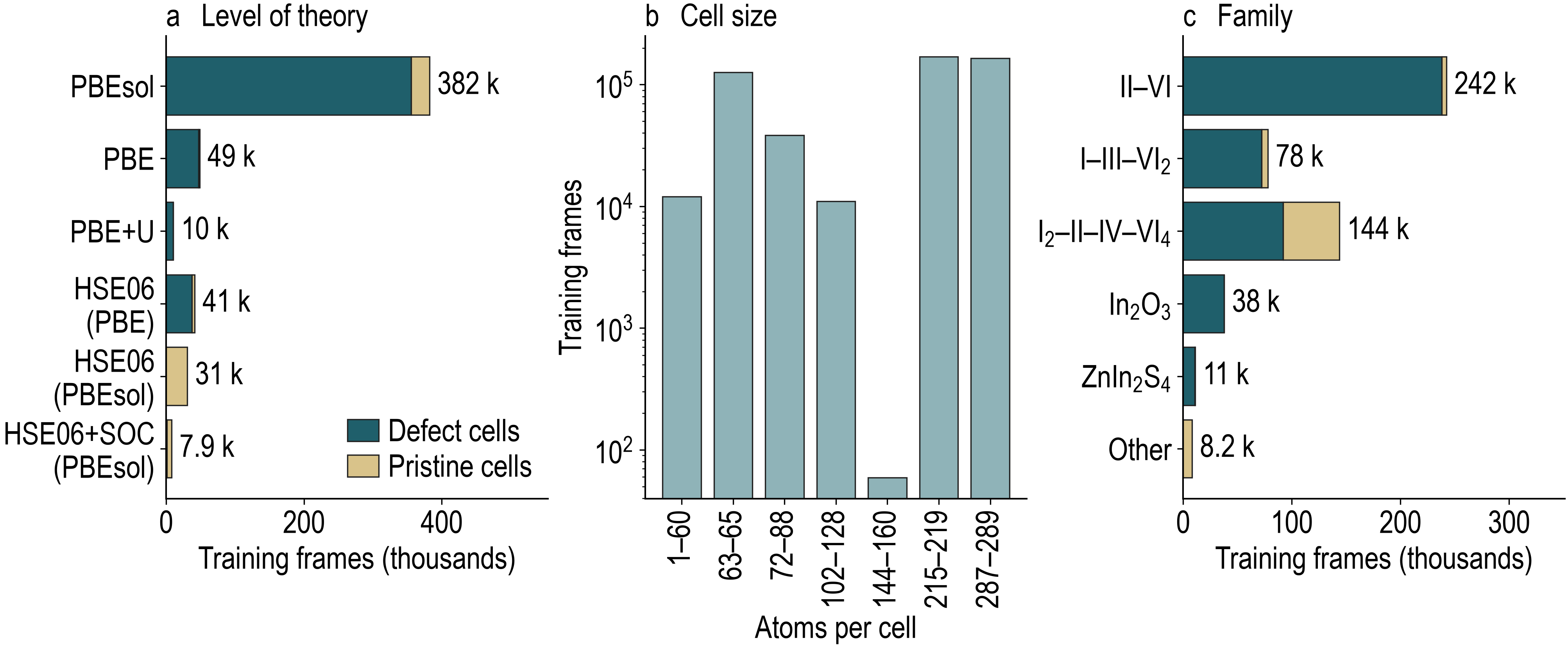}
\caption{Training frames by (a) level of theory, with defect and pristine cells shown separately, (b) cell size, and (c) semiconductor family. In (a), the HSE06 (PBEsol) and HSE06+SOC (PBEsol) levels hold 143 and 918 defect frames, which are too few to be visible.}
\label{fig:training}
\end{figure}

\begin{figure}[!htbp]
\centering
\includegraphics[width=0.85\textwidth]{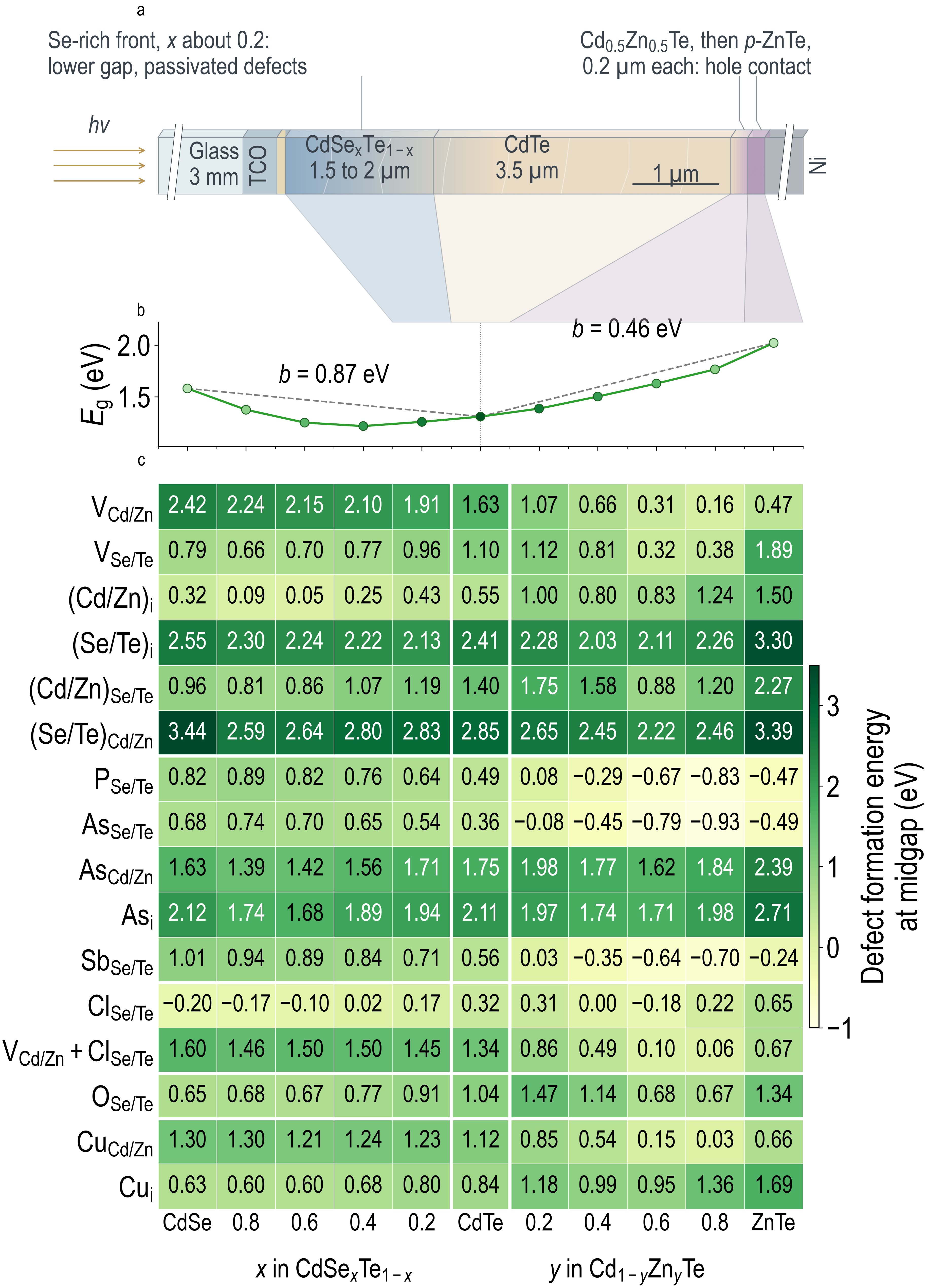}
\caption{As Figure~\ref{fig:alloy}, at the cation-rich limit.}
\label{fig:alloyS}
\end{figure}

\begin{figure}[!htbp]
\centering
\includegraphics[width=0.9\textwidth]{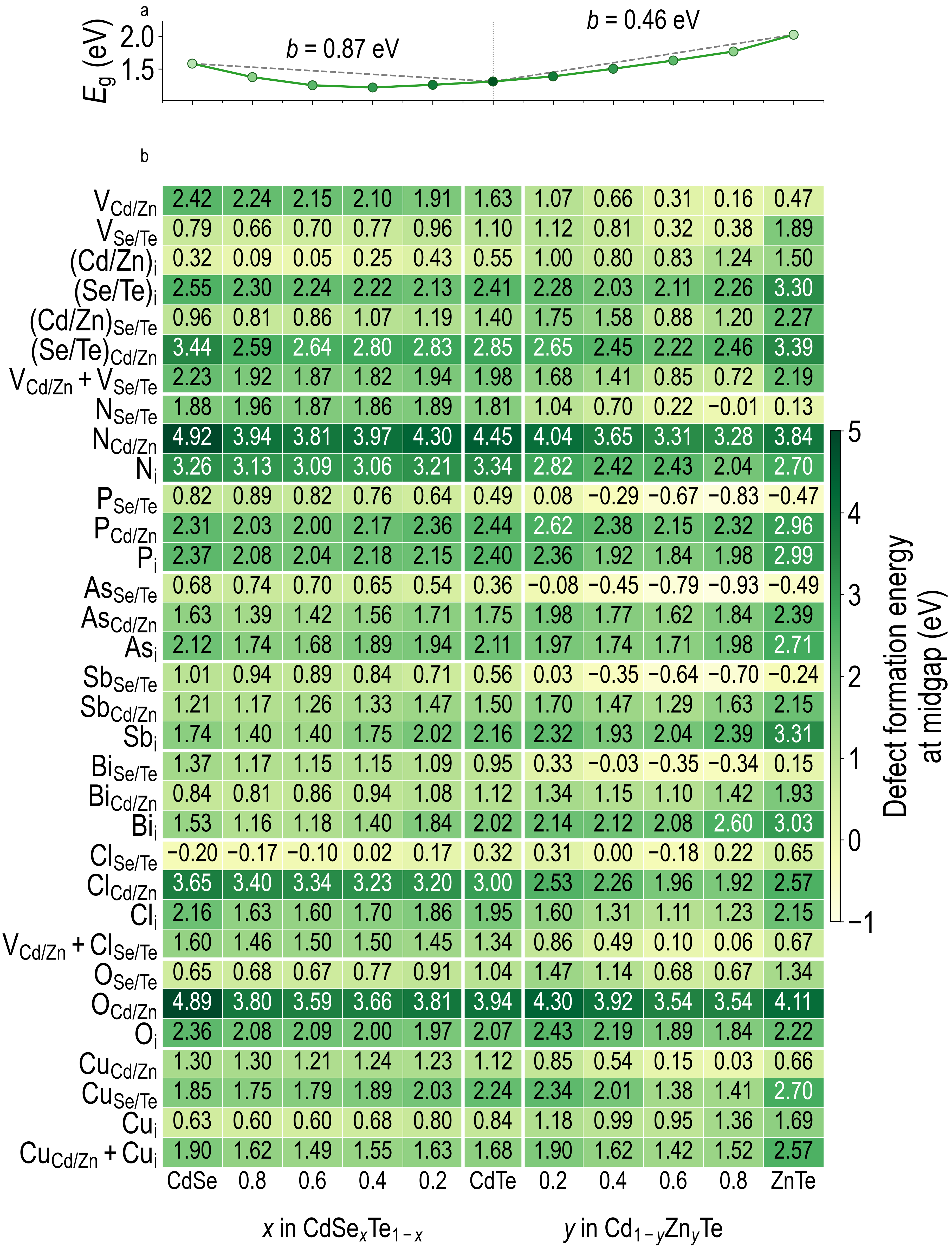}
\caption{(a) Band gaps as in Figure~\ref{fig:alloy}(b). (b) \texttt{DefectNet} formation energies at midgap and the cation-rich limit for all 33 defect classes of the screen, in steps of 0.2 in $x$ and $y$; each cell is the lowest value over sites and charge states $+2$ to $-2$.}
\label{fig:alloyS2}
\end{figure}

\begin{figure}[!htbp]
\centering
\includegraphics[width=0.9\textwidth]{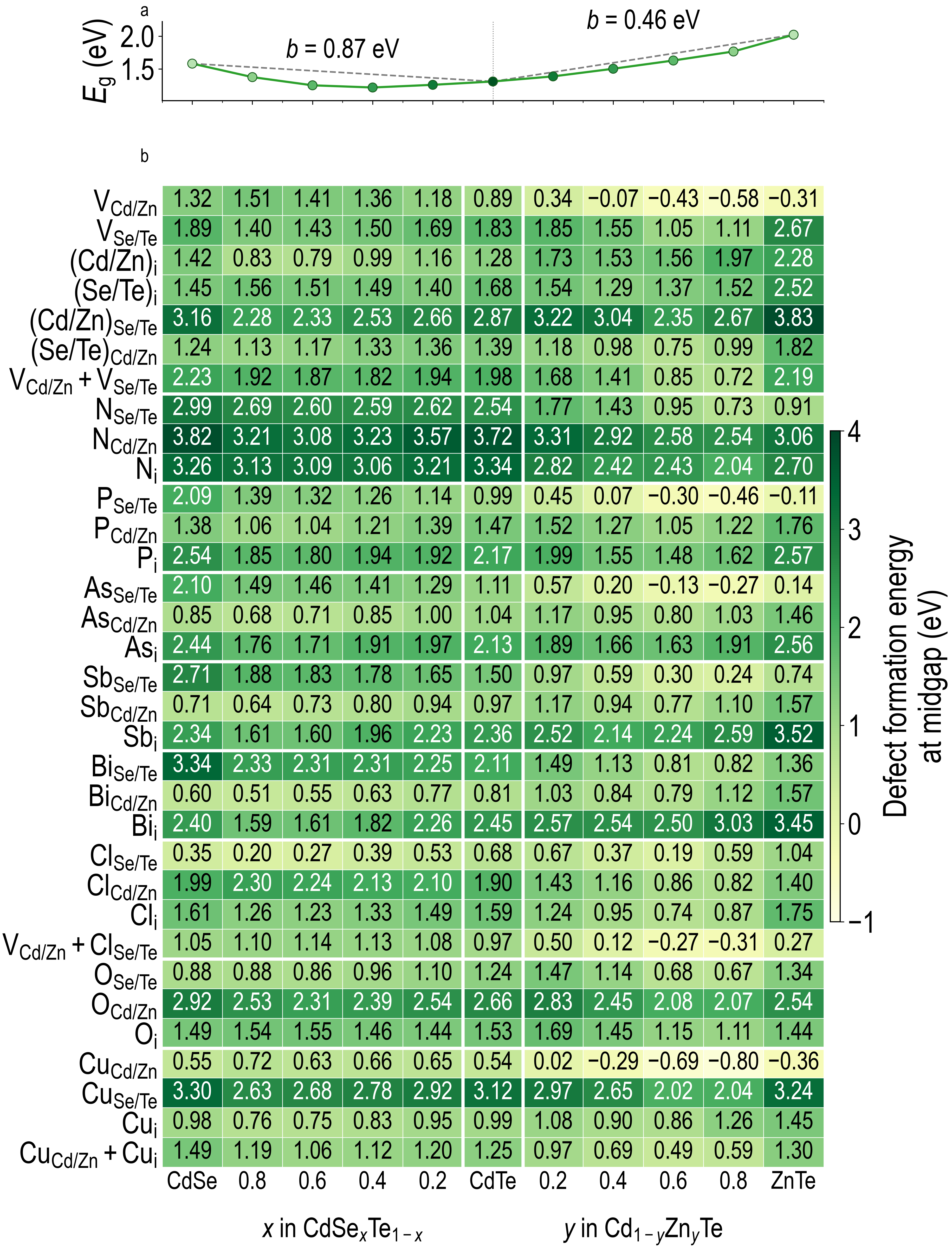}
\caption{As Figure~\ref{fig:alloyS2}, at the anion-rich limit.}
\label{fig:alloyS3}
\end{figure}

\clearpage

\twocolumngrid
\begingroup
\renewcommand{\label}[1]{}
\renewcommand{\bibsection}{\section*{Supplementary references}}
\renewcommand{\bibnumfmt}[1]{[S#1]}

\endgroup
\onecolumngrid

\end{document}